\documentclass[
aps,
prd,
twocolumn,
superscriptaddress,
floatfix,
showpacs,
showkeys,
preprintnumbers,
nofootinbib,
longbibliography,
  amsmath,amssymb,
  aps,
  prd
]{revtex4-2}

\usepackage{cancel}
\usepackage{multirow}

\usepackage{graphicx}
\usepackage{dcolumn}
\usepackage{bm}

\usepackage[colorlinks=true,
linkcolor=purple,
citecolor=blue
]{hyperref}

\usepackage[english]{babel}
\usepackage{xcolor}
\usepackage{mathtools}
\usepackage{pdfsync}

\usepackage{slashed}

\usepackage[squaren]{SIunits}

\def \beq  {\begin{equation}}
\def \eeq  {\end{equation}}

\newcommand{\overbar}[1]{\mkern 1.5mu\overline{\mkern-1.5mu#1\mkern-1.5mu}\mkern 1.5mu}
\newcommand{\MSbar}{\overbar{\text{MS}}}

\DeclareMathOperator{\Li}{Li}

\def\II{\hbox{{1}\kern-.25em\hbox{l}}}

\newcommand \widebar [1] {\overline{#1}}

\newcommand{\half}{\mbox{\small{$\frac{1}{2}$}}}

\begin{document}
\allowdisplaybreaks

\preprint{\textsf{PUBDB-2026-02853}}

\preprint{\textsf{MPP-2026-228}}

\title{ \Large
Complex cubic model at  order  $1/N^3$ }

\author{John A. \surname{Gracey}}
\email{gracey@liverpool.ac.uk}
\affiliation{Theoretical Physics Division, Department of Mathematical Sciences, University of Liverpool, P.O. Box 147, Liverpool, L69 3BX,
United Kingdom}

\author{Alexander~N.~\surname{Manashov}}
\email{alexander.manashov@desy.de}

\affiliation{II.~Institut f\"ur Theoretische Physik, Universit\"at Hamburg, D-22761 Hamburg, Germany}

\affiliation{Institut f{\"u}r Theoretische Physik, Universit{\"a}t Regensburg, D-93040 Regensburg, Germany}

\author{Sven-Olaf~\surname{Moch}}
\email{sven-olaf.moch@desy.de}

\affiliation{II.~Institut f\"ur Theoretische Physik, Universit\"at Hamburg, D-22761 Hamburg, Germany}

\author{Leonid~A.~\surname{Shumilov}}
\email{shum@mpp.mpg.de}

\affiliation{II.~Institut f\"ur Theoretische Physik, Universit\"at Hamburg, D-22761 Hamburg, Germany}
\affiliation{Max-Planck-Institut f\"ur Physik (Werner-Heisenberg-Institut), Boltzmannstr. 8, 85748 Garching bei München, Germany}

\begin{abstract}%
We present the results of a detailed study of the $O(N)$-symmetric complex cubic model using the $1/N$ expansion method.
A distinctive feature of this model is the absence of a $1/N$ correction to the basic vertex, which allows us to
calculate the critical exponents of both fundamental fields up to order $1/N^3$,
as well as the scaling dimensions of a number of low-dimension composite operators. We find that, as a rule, scaling dimensions diverge
as $d \to 3$, and we discuss the nature of such divergences as well as possible ways to address them.
\end{abstract}

\date{\today}
\maketitle
\section{Introduction}\label{sect_introduction1}%
The universality hypothesis~\cite{Kadanoff:1966wm,Wilson:1973jj} states that physical systems that differ on the fundamental level but
share essentially the same symmetry properties, exhibit identical physical behavior close to their critical points. The most famous example
is the critical equivalence of the three-dimensional Heisenberg ferromagnet and the scalar $\varphi^4$ theory~\cite{Wilson:1973jj}.
Critical exponents for the $d = 3$ case are obtained by calculating them within the $\epsilon$-expansion, assuming $d = 4 - 2\epsilon$, to
sufficiently high orders, followed by extrapolation to $\epsilon=1/2$. For reviews, see Refs.~\cite{Zinn-Justin:1989rgp,Vasilev:2004yr} and
\cite{Kompaniets:2017yct,Henriksson:2022rnm} for recent developments and references.

For theories with a large symmetry group, such as the $O(N)$-symmetric $\varphi^4$ model, critical exponents can also be calculated as
$1/N$ series with coefficients depending on the spatial dimension $d$: $\omega(d) = \sum_{k>0} \omega_k(d)/N^k$. The functions
$\omega_k(d)$ effectively sum an infinite number of terms in the $\epsilon$-series at a given order in $1/N$. Although this method does not
yield reliable estimates of critical exponents for small $N$, it provides access to properties inaccessible within the framework of
standard perturbation theory.

As expected, the calculation within the $1/N$ method is significantly more complex than in the $\epsilon$-expansion. Critical exponents
for fundamental fields at order $1/N^3$ were obtained only for certain
models by the conformal bootstrap technique~\cite{Vasiliev:1982dc,Gracey:1991yz,%
Derkachov:1993uw,Gracey:1993kc,Gracey:2021yyl}.
For composite operators, only a few results are available, and they never go beyond order $1/N^2$, see e.g.
Refs.~\cite{Gracey:1993sn,Ciuchini:1999wy,Gracey:2018qba,Manashov:2016uam,Manashov:2026tcd}. These results appear to indicate that the
critical dimensions are smooth functions of $d$ interpolating between different physical dimensions. However, there are signs that this
picture is oversimplified (see e.g. Refs.~\cite{Lang:1993ct, Derkachov:1998js, Korchemsky:2015cyx, Li:2025knf, Delmastro:2026dpw}).
It was recently shown~\cite{Manashov:2026tcd} that the correction exponent in the chiral Heisenberg model has a
pole as $d \to 3$, which can be explained by a change in the mixing pattern  upon the transition from $d \neq 3$ to $d = 3$.
Interestingly, a similar pattern seems to appear within the continuation of the $\epsilon$-expansion in the critical Ising
model~\cite{Henriksson:2022gpa}.

In the present paper, we would like to investigate this problem in greater detail. To this end, we construct a $1/N$ expansion for a
``toy'' complex cubic model~\cite{Manashov:2025kgf, Gracey:2026obn}. A distinctive feature of this model is the absence of corrections of
order $1/N$ to the basic vertex, which significantly reduces the number of diagrams  at high orders. This has enabled us to calculate the
scaling dimensions of both the basic and auxiliary fields, as well as the critical dimensions of certain operators, at order $1/N^3$.
Another advantage of the model is that the additional $U(1)$ symmetry leads to a more diverse set of possible operators in comparison to
the usual non-linear $\sigma$ model (NLS), its real counterpart. In view of the possible emerging mixing at $d = 3$, this introduces
low-dimensional operators whose mixing is not protected by specific properties. Our results show that, as a rule, critical dimensions
become singular as $d \to 3$, and it is precisely the absence of singularities as $d \to 3$ for certain scaling dimensions that requires
explanation.

The paper is organized as follows.  The model under consideration is described in Section~\ref{sect:model}. In Section~\ref{sect:largeN},
we recall the details of the $1/N$ expansion technique and present our results for the critical dimensions of the basic and auxiliary
fields. A four-dimensional model belonging to the same universality class is constructed in Section~\ref{sect:d=4} and in
Section~\ref{sect:lagd6} we consider the corresponding six-dimensional model. The critical dimensions for some low-dimensional composite
operators are presented in Section~\ref{sect:LDO}. In Section~\ref{sect:d3lim} we discuss the singularities arising in the $d \to 3$ limit
in certain critical dimensions. Section~\ref{sect:summary} contains the concluding remarks and the Appendices contain details of
calculations. For the reader's convenience, the main results of the $1/N$ expansion are collected in the ancillary file.

\section{Complex cubic  model}\label{sect:model}%
\allowdisplaybreaks The model under consideration was  introduced in Ref.~\cite{Manashov:2025kgf} and  describes a system of two complex
scalar fields --- $N$-component field $\varphi^a$ and $O(N)$ scalar $\sigma$~\footnote{The model is a particular case of the generic cubic
model considered in Ref.~\cite{Gracey:2020tkk}.}
\begin{align}
\label{varphi31N}
S&=\int d^dx \left\{\partial\varphi\partial\bar\varphi + \partial\sigma \partial\bar\sigma - \frac12 g\Big(\varphi^2\sigma
    +\bar\varphi^2\bar \sigma \Big)\right\}\,.
\end{align}
Here $\varphi^2 = \sum_{a=1}^N(\varphi^a)^2$, $ \varphi \bar\varphi = \sum_{a=1}^N \varphi^a\bar\varphi^a$, etc.
The action is invariant under $O(N)$
\begin{align}
\varphi\to U \varphi, && UU^T=\II_N
\end{align}
and $U(1)$ rotations
\begin{align}
\varphi\to e^{i\alpha} \varphi, && \sigma \to e^{-2i\alpha} \sigma.
\label{u1rotation}
\end{align}
The corresponding conserved currents take the form
\begin{subequations}
\begin{align}
J^{ab}_\mu &=\varphi^a \partial_\mu\bar\varphi^b -\varphi^b \partial_\mu\bar\varphi^a,
\\[2mm]
S_\mu &= \varphi\partial_\mu \bar\varphi   - \partial_\mu\varphi \bar\varphi
		-2(\sigma\partial_\mu\bar\sigma -\partial_\mu\sigma \bar\sigma)\,.
\end{align}
\end{subequations}
The $O(N)\otimes U(1)$ symmetry guarantees that the model is multiplicatively renormalizable in $d=6$,
\begin{align}
S_R(\varphi,\sigma,g) =S(\varphi_0,\sigma_0,g_0)=S(Z_\varphi  \varphi, Z_\sigma\sigma, M^\epsilon Z_g g)\,.
\end{align}
Contrary to the ordinary $\varphi^3$ model, in the model under consideration the one-loop beta function $\beta(g)=M dg/dM$  is positive,
and below six dimensions, $d=6-2\varepsilon$, the model has an infrared stable critical point, $\beta(g_*)=0$.

At the first orders of perturbation theory, the anomalous dimensions $\gamma_\sigma, \gamma_\varphi$ and the $\beta$ function take the
following form (as usual, we define $u=g^2/(4\pi)^3$ ):
\begin{widetext}
\begin{subequations}
\label{gammaeps}
\begin{align}
\gamma_\sigma(u) &=\frac1{12} Nu   -\frac{11}{216} Nu^2
+  \frac1{12}{Nu^3}\left(\frac{103 N}{648}+\frac{2677}{1296}-\zeta_3\right)
\\
&
+ N u^4 \left(
\frac{20255}{104976}
+ \frac{76021 N}{419904}
- \frac{1589 N^2}{3359232}
- \frac{5 (N + 2)}{18} \zeta_5
- \frac{(N + 4)}{144} \zeta_4
- \frac{(N^2 - 198 N - 772)}{2592} \zeta_3
\right)
+ O(u^5),
\notag
\\[2mm]
\gamma_\varphi(u) =& \frac{1}{6} u -\frac{11(N+2)}{432} u^2
+ \frac{u^3}6\left( -\frac{13N^2}{5184}+\frac{641 N}{2592} +\frac{2461}{1296}-\zeta_3\right)
\notag
\\
&
+ \left(
\frac{457457}{839808}
+ \frac{249265 N}{839808}
- \frac{3365 N^2}{419904}
+ \frac{N^3}{2239488}
- \frac{5 (N + 2)}{9} \zeta_5
- \frac{(N + 4)}{72} \zeta_4
+ \frac{(N^3 + 1052 N + 2544)}{5184} \zeta_3
\right) u^4
\notag
\\
&
+ O(u^5),
\\[2mm]
\beta(u) =& -2\epsilon u +\frac{N+4}6 u^2 -\frac{11 N+119}{54} u^3
+ \left( \frac{193 N^2}{7776} -\frac{ 9217 N}{7776} -\frac{2939}{1944}
-\frac{ N+4} 6 \zeta_3
\right) u^4
\notag\\
&
+ \left(
- \frac{829471}{839808}
+ \frac{465415 N}{279936}
+ \frac{4447 N^2}{23328}
- \frac{793 N^3}{3359232}
- \frac{5 (N + 4) (N + 2)}{36} \zeta_5
- \frac{(N + 4)^2}{288} \zeta_4
\right.
\notag \\
& \quad ~\,
\left.
+ \frac{(33 N^2 - 1856 N - 8)}{864} \zeta_3
\right) u^5
+ O(u^6).
\end{align}
\end{subequations}
\end{widetext}
The critical dimensions of the leading-twist operators in this model can be found in~\cite{Manashov:2025kgf}.

The $\beta$ function vanishes at $u=u_*$
\begin{align}
u_* &=\frac{12\epsilon}{N+4} +\left(\frac{4\epsilon}{N+4}\right)^2\left(11+\frac{75}{N+4}\right)+O(\epsilon^3).
\end{align}
At the critical coupling, $u=u_*$,
the model  exhibits conformal invariance and  serves as an example of  conformal field theory (CFT).


The existence of the  stable  critical point in $d<6$ dimensions is related to the fact that there are no corrections to the interaction
vertex at one loop. This  property also  significantly reduces the number of higher-order diagrams, making this model very attractive for
theoretical analysis. In the next section, we construct the $1/N$ expansion for the model.

\section{Large $N$ expansion  }\label{sect:largeN}
In our analysis we follow the lines of Refs.~\cite{Vasiliev:1975mq,Vasilev:2004yr}. The  inverse propagator of  the $\sigma$ field receives
a contribution from the $\varphi$ loop  equal to  $\sim N p^{2(\mu-2)}=N p^{2(1-\epsilon)}$.~\footnote{Here and in what follows we use the
standard notation $\mu = d/2$.} For  fixed $\epsilon$ this term becomes dominant for small momenta compared to the  $p^2$ contribution from the kinetic term in the action~\eqref{varphi31N}. Thus in the critical regime the partition function can be written as follows
\begin{align}\label{ZJ}
Z(J)&= \frac{1}{\mathcal{N}}\int D\Phi D\bar\Phi \exp\Big\{-S(\Phi) + \bar J\Phi + J\bar\Phi\Big\},
\end{align}
where $\Phi=\{\varphi,\sigma\}, J=\{j_\varphi, j_\sigma\} $ and
\begin{align}
S&=\int d^d x \left\{\partial\varphi\partial\bar\varphi +\sigma K\bar \sigma  - \frac12 \Big(\varphi^2\sigma
    +\bar\varphi^2\bar \sigma \Big) -  \sigma K\bar\sigma   \right\}
 \notag\\
    &=S_0 +S_\text{int}.
\label{actlargen}
\end{align}
Here $S_0$ comprises the first two terms in the action, while the last two belong to $S_\text{int}$. The kernel $K$  is defined by the
condition that the term $\sigma  K \bar \sigma$ in $S_\text{int}$ cancels  the insertion of a simple $\varphi$ loop  into the $\sigma$ lines.
Namely,
\begin{align}
K(x)+\frac12 N D_\varphi^2(x)=0,
\end{align}
where $D_\varphi(x)$ is the propagator of the  field $\varphi$
\begin{align}
D_\varphi(x)=\frac{a(1)}{4\pi^\mu} \frac{1}{(x^2)^{\mu-1}} && \text{and}
                                  && a(\alpha)=\frac{\Gamma(\mu-\alpha)}{\Gamma(\alpha)}.
\end{align}
Since $D_\sigma =K^{-1}\sim 1/N$, we obtain a systematic $1/N$ expansion for the partition function \eqref{ZJ}. However, despite the fact
that the theory is considered in non-integer dimensions, the loop diagrams diverge, and the theory needs to be regularized. The most
convenient way to do it is to modify the kernel $K$ in the free part ($S_0$) of the action \cite{Vasiliev:1975mq},
\begin{align}
K(x)\mapsto K_\Delta(x)= \widehat{C}(\Delta) (M^2 x^2)^{-\Delta} K(x)\,.
\end{align}
This is a particular case of the analytic regularization, see Refs.~\cite{Speer:1968qxh,Speer:1969sjv} for details. The function $
\widehat{C}(\Delta)$ is arbitrary except for the condition $\widehat{C}(0)=1$. Different choices of $\widehat{C}(\Delta)$ result in a finite renormalization for the Green
functions and do not affect the critical exponents. We fix the function $\widehat{C}(\Delta)$ by requiring that the propagator of the $\sigma$-field
has the form
\begin{align}
D_{\sigma}(x)= \frac{ \widehat{B}(\mu) }N \frac{(x^2M^2)^{\Delta}}{(x^2)^{2}}, &&\widehat{B}(\mu)=-\frac{32 a(2-\mu)}{a(2)a^2(1)}\,.
\end{align}
Divergences in the diagrams arise as poles in $\Delta$ and are removed by the $R$ operation~\cite{Vladimirov:1979zm}. The renormalized action takes the form
\begin{align}
\label{SR}
S_R &= \int  d^dx \Big\{  Z_1\partial \varphi\partial\bar\varphi
+  \sigma K_\Delta\bar \sigma
\notag\\
&\quad
-\frac12{Z_2}\left(\varphi^2\sigma + \bar\varphi^2\bar\sigma\right) - \sigma K \bar\sigma\Big\}.
\end{align}
However, the renormalization  is not multiplicative~\cite{Vasiliev:1975mq,Vasilev:2004yr}, i.e. $S_R(\varphi,\sigma)\neq
S(Z_\varphi\varphi,Z_\sigma\sigma)$. As a result, anomalous dimensions of fields and operators generally cannot be extracted from the
corresponding renormalization factors. Fortunately, this only happens starting at order~$1/N^3$. In the MS scheme, the anomalous
dimensions of  operators and fields up to the order $1/N^2$ can be determined as
follows~\cite{Vasiliev:1993ux,Derkachov:1997ch,Derkachov:1998js}:
\begin{itemize}
\item multiply the propagator of the $\sigma$ field by an auxiliary parameter $w$, $D_\sigma\mapsto w\times D_\sigma$, and calculate  the
    corresponding diagrams using this propagator.
\item let $\mathcal O_i$ be a system of operators mixing under renormalization
\begin{align}
[\mathcal O_i(\Phi)]=Z_{ik}(w)\mathcal O_k(\Phi_0), && Z=1+\sum_{a=1}^\infty \frac{Z^{(a)}(w)}{\Delta^a},
\end{align}
where $\Phi_0=\{Z_\varphi \varphi, Z_\sigma \sigma\}$. The anomalous dimensions can be obtained as follows~\cite{Derkachov:1997ch}
\begin{align}
\label{gammas}
\gamma_\Phi &=-2w\partial_w Z^{(1)}_\Phi(w)\Big|_{w=1} + O(1/N^3)\,,
\notag\\[2mm]
\gamma_{ik} &=2w\partial_w Z^{(1)}_{ik}(w)\Big|_{w=1} + O(1/N^3)\,.
\end{align}
\end{itemize}
The operator $w\partial_w$  in~\eqref{gammas} counts the number of  $\sigma$ lines in the  diagrams that contribute to the renormalization
factors. If a renormalization factor has the form $Z=1+O(1/N^2)$, the above equations are valid up to   $O(1/N^4)$ terms.

\vskip 2mm

\begin{figure}[t]
\centerline{\includegraphics[width=0.95\columnwidth]{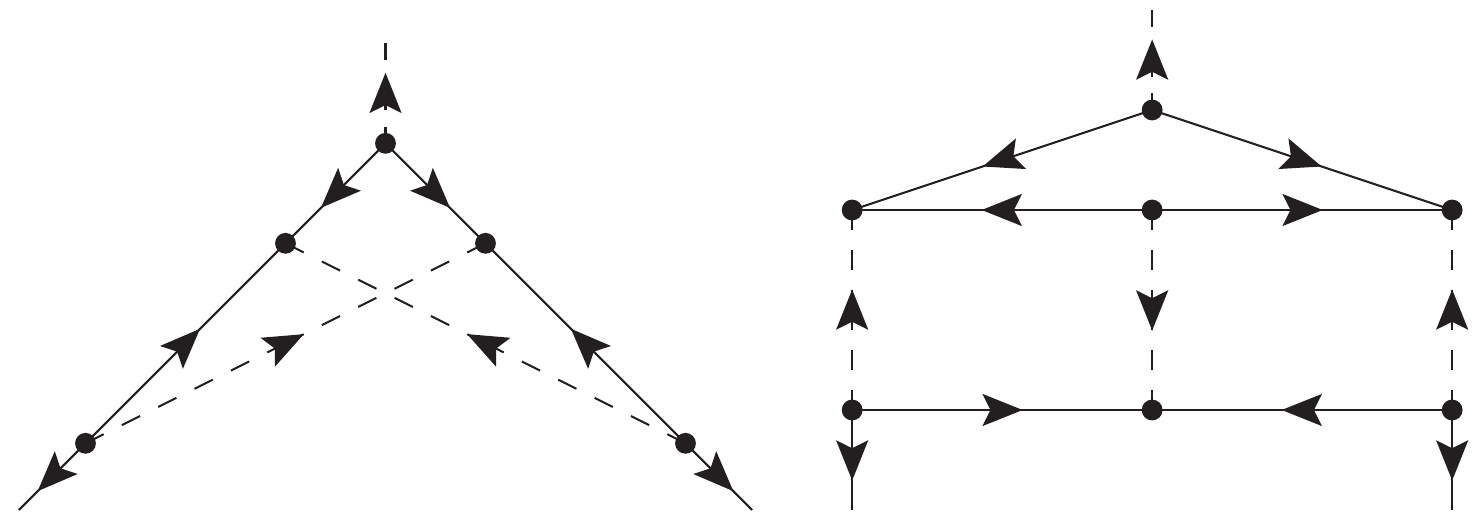}}
\caption{\sf  Vertex correction diagrams at order $1/N^2$.
The solid lines stand for the propagator $D_\varphi$, and the dashed line for $D_\sigma$.
\label{fig:vertex2}
}
\end{figure}
It should be noted that the model~\eqref{SR} can be viewed as a complex extension of the conventional NLS model. One of
the features of this model is the absence of loop corrections to the basic triple vertex at order~$1/N$, which considerably simplifies
calculations. For example, there are only two diagrams at order $1/N^2$ contributing to the factor $Z_2$, see Fig.~\ref{fig:vertex2}.

For the critical indices of the fields $\varphi$ and $\sigma$
\begin{align}\label{etakappa}
\Delta_\varphi &=\mu-1+\gamma_\varphi=\mu-1+\eta/2,
\notag\\
\Delta_\sigma &= 2+\gamma_\sigma =2-\eta -\kappa
\end{align}
with
\begin{align}\label{etakappaLargeN}
\eta&={\eta_1}/N  + {\eta_2}/{N^2} + {\eta_3}/{N^3} + O(1/N^4),
\notag\\
\kappa&={\kappa_1}/{N} + {\kappa_2}/{N^2} + {\kappa_3}/{N^3} + O(1/N^4), \notag \\
\gamma_{\sigma}&= \gamma_{\sigma, 1}/N + \gamma_{\sigma, 2}/N^2 + \gamma_{\sigma,3}/N^3 + O(1/N^4),
\end{align}
we find the first three orders
\begin{flalign}
\eta_1 &= \frac{4(2-\mu) \Gamma(2\mu-2)}{\Gamma(\mu-1)^2 \Gamma(2-\mu)
            \Gamma(\mu+1) },
\\
\frac{\eta_2}{\eta_1^2}  & =
B_2 + \frac12\left(-1+\frac1\mu+\frac1{\mu-1}+\frac{2}{\mu-2}\right),
\\
\frac{\eta_3}{\eta_1^3} &=\frac32 B_2^2-\frac12 C_2+\frac14 C(1)+
B_2\Biggl(2 \mu^2+\mu-2+\frac{3}{2 \mu}
\notag\\
&\quad +\frac{3}{2 (\mu-1)}
       -\frac{9}{2 (\mu-2)}-\frac{16}{(\mu-2)^2}-\frac{6}{(\mu-2)^3}\Biggr)
\notag\\
&\quad
 +2 \mu^2+ 5 \mu  +\frac{23}2 - \frac{9}{4 \mu} + \frac{1}{2 \mu^2} - \frac{3}{2(\mu-1)}
\notag\\
&\quad
+\frac{1}{2(\mu-1)^2}
 + \frac{99}{4 (\mu-2)}
-\frac{3}{2 (\mu-2)^2}
-\frac{10}{(\mu-2)^3}
\notag\\
&\quad
-\frac{2}{(\mu-2)^4}, &
\end{flalign}
and
\begin{flalign}\label{kappaLargeN}
\kappa_1&=0,
\notag\\
\frac{\kappa_2}{\eta_1^2}&=-\frac12\frac{\mu^2(\mu-1)}{(\mu-2)^3}
\Big(1+4(2\mu-3)(3-\mu)\Big)\,,
\\
\frac{\kappa_3}{\eta_1^3} &=\frac{16\mu^2(\mu-1)(2\mu-3)^2}{\eta_1(\mu-2)^5}\Bigl[\frac52+(\mu-2)^2 C_3\Bigr]
\notag\\
&\quad
+ \frac{\mu^3(\mu-1)^2(2\mu-3)}{(\mu-2)^4}
\Biggl\{
6\widebar\Pi_1 + 4\widebar{J}_1-\frac23 D_3
\notag\\
&\quad
-\frac23 B_3^3
 - 2B_3 C_3- 16C(1)B_3
\notag\\
&\quad
+\left(4(2-\mu)-\frac{3}{\mu-2}\right)C_3
+\frac{(2\mu-3)(2\mu-5)}{\mu-2} B_3^2
\notag\\
&\quad
+\left(24(\mu-2)-\frac{28}{\mu-2} +\frac{15(\mu-2)}{2(2\mu-3)}\right) C(1)
\notag\\
&\quad
+\Biggl(22-8\mu -\frac{34}{3\mu} +\frac3{\mu-1}-\frac{8}{(\mu-2)^2}
\notag\\
&\quad +\frac{2}{3(2\mu-3)}\Biggr) B_3
 +2
 -\frac{181}{18\mu}
 -\frac{7}{\mu-1}
 -\frac{5}{\mu-2}
 \notag\\
 &\quad
 -\frac{10}{(\mu-2)^3} +\frac{46}{9(2\mu-3)} +\frac2{3(2\mu-3)^2}
 \Biggr\}. &
\end{flalign}
Here we use the notation
\begin{align}
B_k&=B(k-\mu)-B(1),\\
\notag
C_k&=C(k-\mu)-C(1),\\
\notag
D_k&=D(k - \mu) - D(1),
\intertext{and}
B(\alpha) &=\psi(\alpha)+\psi(\mu-\alpha),
\notag \\
C(\alpha) &= \partial_\alpha B(\alpha)=\psi^\prime(\alpha)-\psi^\prime(\mu-\alpha),
\notag \\
D(\alpha) &= \partial_\alpha C(\alpha)=\psi^{\prime\prime}(\alpha) + \psi^{\prime\prime}(\mu-\alpha),\label{eq:BCD}
\end{align}
where $\psi(\alpha)$ stands for the usual digamma function.  The functions $\widebar{\Pi}_1$ and $\widebar{J}_1$, as well as details of the
calculation of $\kappa_3$, can be  found in Appendix~\ref{app:vertex-corrections}. The critical exponent $\eta_3$ was calculated using
conformal bootstrap, for details see Ref.~\cite{Gracey:2026obn}.

Expanding $\gamma_\varphi$ and $\gamma_\sigma$ in the vicinity of $d=6$ in a series in $\epsilon$, we obtain full agreement with the
$\epsilon$-expansion of the corresponding indices~\eqref{gammaeps} up to $O(\epsilon^4)$ terms.

\begin{figure}[t]
\centerline{\includegraphics[width=0.85\columnwidth]{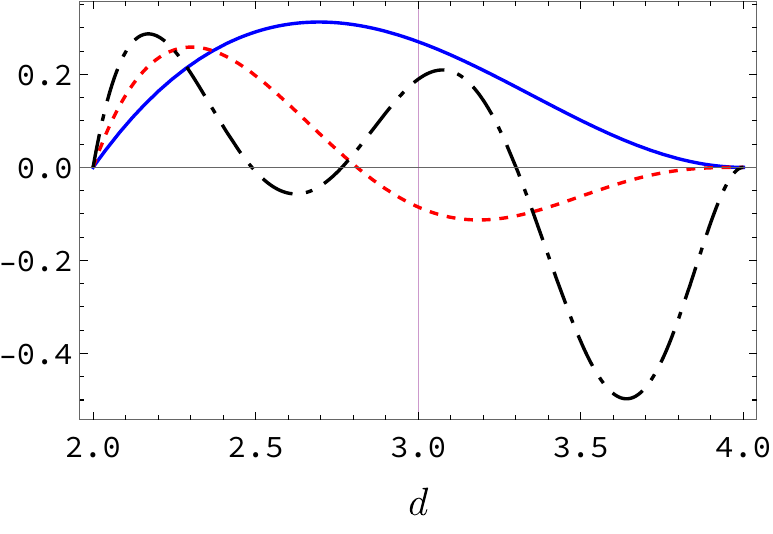}}
\caption{\sf  The indices $\eta_1$ (solid),  $\eta_2$ (dashed) and $\eta_3$ (dot-dashed) as functions of $d$ on the interval $2<d<4$.
\label{fig:etad24}
}
\end{figure}

\begin{figure}[t]
\centerline{\includegraphics[width=0.85\columnwidth]{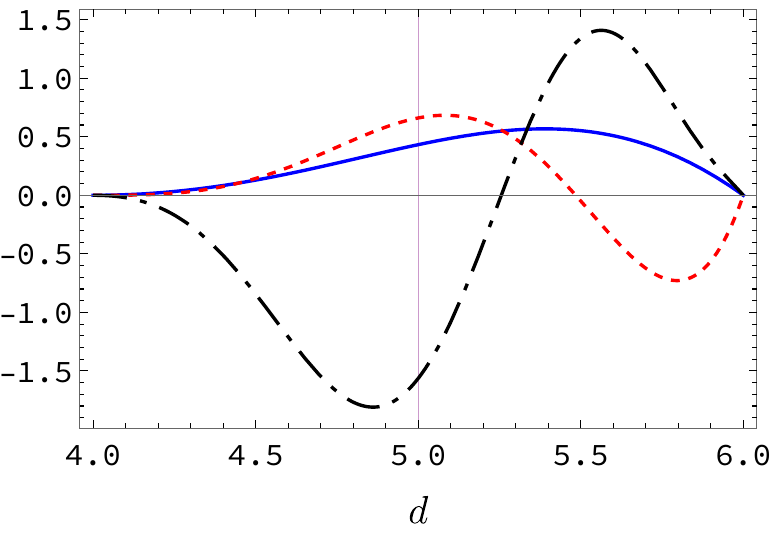}}
\caption{\sf  The indices $\eta_1$ (solid),  $\eta_2$ (dashed) and $\eta_3/10$ (dot-dashed) as functions of $d$ on the interval $4<d<6$.
\label{fig:etad46}
}
\end{figure}

We plot the coefficients $\eta_1$, $\eta_2$, $\eta_3$
as functions of space-time dimension $d$ on the interval $2<d<4$ (Fig.~\ref{fig:etad24}) and $4<d<6$ (Fig.~\ref{fig:etad46}).
One sees that $|\eta_{1,2,3}|$  are of the same magnitude in the  interval $2<d<4$, while in the interval $4<d<6$ the index $\eta_3$
becomes large. Comparing  the complex cubic model and the NLS model  in $d=3$, one  sees that the ratio $|\eta_k/\eta_k^\text{NLS}|$
decreases with $k$, probably indicating better convergence properties in the complex cubic model,
  \begin{align}
  \eta|_{ d=3}
  &=0.270/N -0.085/N^2 + 0.190/N^3+\ldots,
  \notag\\[2mm]
  \eta|_{ d=3}^{\text{NLS}}
  &=0.270/N -0.195/N^2 -1.88/N^3 + \ldots.
  \end{align}

\begin{figure}[t]
\centerline{\includegraphics[width=0.85\columnwidth]{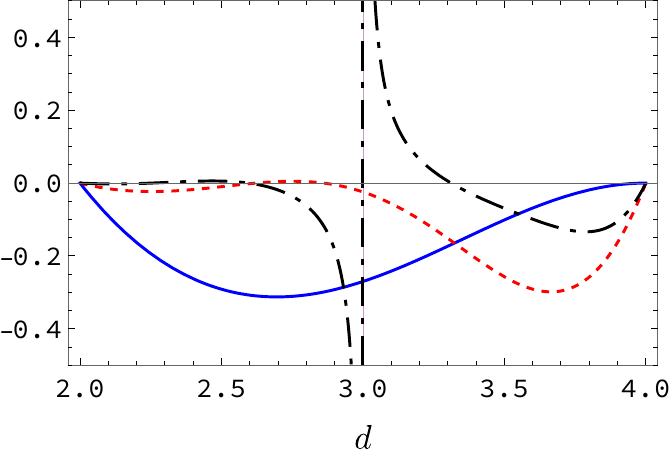}}
\caption{\sf  The indices $\gamma_{\sigma,1}$ (solid),  $\gamma_{\sigma,2}/10$ (dashed) and
$\gamma_{\sigma,3}/10^2$ (dot-dashed) as functions of $d$ on the interval $2<d<4$.
\label{fig:sigma24}
}
\end{figure}

\begin{figure}[t]
\centerline{\includegraphics[width=0.85\columnwidth]{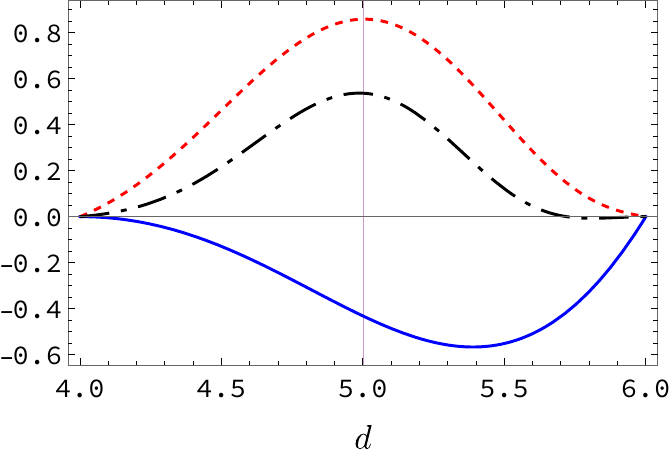}}
\caption{\sf  The indices $\gamma_{\sigma,1}$ (solid),  $\gamma_{\sigma,2}/40$ (dashed) and $\gamma_{\sigma,3}/40^2$
(dot-dashed) as functions of $d$ on the interval $4<d<6$.
\label{fig:sigma46}
}
\end{figure}

We also plot the coefficients $\gamma_{\sigma, 1}$, $\gamma_{\sigma, 2}$ and $\gamma_{\sigma,3}$ for  the interval $2 < d < 4$
(Fig.~\ref{fig:sigma24}) and $4 < d < 6$ (Fig.~\ref{fig:sigma46}). In both cases, corrections become more significant at higher orders in
$1/N$, but for the interval $4 < d < 6$ this growth is larger. However, comparing the critical dimension of the $\sigma$ field with NLS at
$d = 3$ we still see better convergence
\begin{align}
\Delta_\sigma(d=3) &=2\left(1-{0.135}/ N - {0.122}/{ N^2}+\ldots \right),
\end{align}
\begin{align}
\Delta^\text{NLS}_\sigma(d=3)& =2\left(1-0.540/N -1.52/ N^2+\ldots\right).
\end{align}
We have not included $1/N^3$ corrections because, remarkably, the index $\kappa_3$ diverges in $d=3$.  This phenomenon, of course, requires
more detailed consideration and we return to this discussion in Section~\ref{sect:d3lim}. Overall, we conclude that in three dimensions the
$1/N$ corrections to the two principal indices in  model~\eqref{SR} are of the same order, if not somewhat weaker  than in the NLS model.

Considering both models in $d = 5$, we see generally much worse convergence
 \begin{align}
  \eta|_{ d=5}  &=0.432/N + 0.660/N^2 - 15.6/N^3+\ldots,
  \notag\\[2mm]
  \eta|^{\text{NLS}}_{d=5} &=0.432/N -8.684/N^2 - 
  {243.345}/N^3 + \ldots,
  \end{align}
\begin{align}
\Delta_\sigma(d=5)&=2\left(1-\frac{0.216} N + \frac{17.2} {N^2}  +   \frac{430} {N^3} + \ldots \right)\,,
\notag\\
\Delta^\text{NLS}_\sigma(d=5)&=2\left(1 + \frac{5.18} N  + \frac{103} { N^2} + \ldots \right)
\end{align}
where we used \cite{Broadhurst:1996yc} to deduce
\begin{equation}
\left. \frac{\eta_3}{\eta_1^3} \right|^{\text{NLS}}_{d=5} ~=~
\frac{375}{2} \pi^2 \ln(2) - \frac{27385}{24} \pi^2 - \frac{7875}{4} \zeta_3
+ \frac{4200061}{450} \,.
\end{equation}
This is structurally more involved compared to the equivalent term of $\eta$ for the chiral model considered here as is apparent from
equation (16) of \cite{Gracey:2026obn}. One sees that in the interval $4<d<6$ the $1/N$ expansion starts to work only for  large $N$. The
reason for this is discussed in the next section.

\section{To four dimensions}\label{sect:d=4}
Let us construct a four-dimensional model belonging to the same universality class as the model~\eqref{SR}. An obvious candidate is
the complex $\varphi^4$ model with the $O(N) \otimes U(1)$ symmetry group
\begin{align}\label{complexphi4}
S &= \int d^d x\left( \partial\bar\varphi\partial\varphi +\frac1{4}
\lambda_1 (\varphi\bar\varphi)^2 +\frac1{4}\lambda_2 \varphi^2\bar\varphi^2\right).
\end{align}
For $\lambda_2=0$ the model is equivalent to  the ordinary $\varphi^4$ model with the  $O(2N)$ symmetry group. We calculate the anomalous
dimension of the field, $\eta = 2\gamma_\varphi$, and $\beta$ functions, $\beta_k=d u_k/d\ln M$, $u_k=\lambda_k/(4\pi)^2$:
\allowdisplaybreaks
\begin{align}
\eta&=
u_1^2 \frac{N+1}{4} + u_1u_2  + \frac{N}2 u_2^2
 -\frac32\Big(u_1^3\frac{(N+1)(N+4)}{24}
\notag\\[2mm]
&\quad
 +u_1^2 u_2\frac{N+4}{4}
+ u_1u_2^2\frac{3N+2}4 + u_2^3 \frac{N^2+4}{12}\Big) +\ldots,
\notag\\
 \beta_{u_1}& = -2\epsilon u_1 + u_1^2(N + 4) + 4u_1u_2 + 4u_2^2
   \notag\\
    &\quad
    -\biggl(   u_1^3\frac{3(3N + 7)}{2} +22u_1^2u_2 
    + (5N + 24)u_1u_2^2
    \notag\\
    &\quad + 4(N + 2)u_2^3\biggr) +\ldots,
    \notag\\
    \beta_{u_2}&= -2\epsilon u_2 + u_2^2N + 6u_1u_2
    -\Big((4 - N)u_2^3
    \notag \\
    &\quad
    + 2(3N + 5)u_1u_2^2 + \frac{5N + 41}{2}u_1^2u_2\Big)+\ldots.
\end{align}
The model has  several critical points, $\beta_k(u_1^*,u_2^*)=0$. The first one is
\begin{align}
u^*_1\simeq 2\epsilon/(N+4),&& u_2^*=0.
\end{align}
At this point the theory is equivalent to the $O(2N)$ $\varphi^4$ theory. Two  other  critical points are
\begin{align}
  \label{eq:critical-couplings-pm}
(u^*_1)^\pm  &\simeq\frac{\epsilon}{N}\frac{1-\delta+3\delta^2\pm\sqrt{1-6 \delta+3\delta^2}}{1+\delta-\frac32\delta^2+\frac94\delta^3},
\notag\\[2mm]
(u^*_2)^\pm &\simeq\frac{\epsilon}{2N}\frac{4-3\delta^2+ \delta\left(1 \mp 3 \sqrt{1-6 \delta+3\delta^2}\right)}{1+\delta
-\frac32\delta^2+\frac94\delta^3},
\end{align}
where $\delta=4/N$. The square roots are positive for $N \leq 2$ or $N\geq 22$.  For large $N$,  the point $(u_k^*)^+$ is  stable, while
the point $(u_{k}^*)^-$ is unstable. Expanding Eq.~\eqref{eq:critical-couplings-pm} in $1/N$ series we see
\begin{align}
(u^*_{1,2})^+\simeq \frac{2\epsilon}N +\ldots,
\end{align}
\begin{align}\label{uminus}
(u^*_{1})^-&\simeq \frac{8\epsilon}{N^2} +O\left(\epsilon^2, N^{-3} \right),
\notag\\
 (u^*_{2})^-&\simeq \frac{2\epsilon}N + O\left(\epsilon^2, N^{-3}\right).
\end{align}
At the unstable critical point the coupling $u_1$ is suppressed by  one power of $N$ and one can  expect  that the model will be equivalent to the
model~\eqref{SR}. Keeping subleading terms in Eq.~\eqref{uminus} one gets
\begin{align}\label{uminuscritical}
(u^*_1)^- =&\frac{8\epsilon}{N^2}\left(1 +\frac{8}{N}+\frac{64}{N^2}\right)
-\frac{16\epsilon^2}{N^2}\left(1+\frac{{21}}N+\frac{{240}}{N^2}\right)
\notag\\
& + O( \epsilon^3,1/N^5) ~,
\notag \\
(u^*_2)^- =&\frac{2\epsilon}{N}\left(1 -\frac{24}{N^2}-\frac{192}{N^3}\right)
-\frac{{4}\epsilon^2}{{N^2}}\left(1 - \frac{{52}}{N} - {\dfrac{824}{N^2}}\right)
\notag \\
& + O( \epsilon^3,1/N^5) ~.
\end{align}
At the critical point~\eqref{uminuscritical}  the index $\eta$ takes the form
\begin{equation}
    \eta_*^{-} = \dfrac{2\epsilon^2}{N}  - \frac1N\left(1 + \dfrac{8}{N}\right)\epsilon^3 + O(\epsilon^4,1/N^3),
\end{equation}
which agrees with the large $N$ expansion \eqref{etakappaLargeN}.

We also calculated the scaling dimensions of the operators $\varphi^2$ and $(\varphi^2)^2$
\begin{align}
\Delta_{\varphi^2} &=
2(\mu-1)+2\gamma_\varphi+u_1+N u_2
\notag\\
&\quad- 2\left(u_1^2 \frac{N+3}4
 +(N+1) u_1 u_2+ u_2^2\right)+\ldots,
 \notag\\
 \Delta_{(\varphi^2)^2}& = 2\Delta_{\varphi^2}
 +4 (u_1+ u_2) -2(N+9)u_1^2
 \notag\\
 &\quad  
 -4(N+4)u_2(u_2+2u_1)+\ldots,
\end{align}
and check that
in the double expansion
\begin{align}
\Delta_{\varphi^2} &=2-\frac{40\epsilon}{N^2}-\frac{2\epsilon^2}N +\frac{152 \epsilon^2}{N^2} + O(\epsilon^3, N^{-3})\,,
\notag\\
\Delta_{(\varphi^2)^2} &= 4 + \dfrac{8\epsilon}{N} - \dfrac{48\epsilon}{N^2} - \dfrac{20\epsilon^2}{N}
 + \dfrac{32\epsilon^2}{N^2} + O(\epsilon^3, N^{-3}),
\end{align}
they agree with the scaling dimensions $\Delta_\sigma,\Delta_{\sigma^2}$ (see~\eqref{etakappa}  and~\eqref{eq:delta-sigma-square} in
Section~\ref{sect:LDO}).
\\[1mm]

The model~\eqref{varphi31N} in $d=6-2\varepsilon$ dimensions, the model~\eqref{complexphi4} in  $d=4-2\epsilon$ dimensions, and  the
model~\eqref{SR} belong to the same universality class. Since for $N < 22$ the values of the  critical couplings in the
model~\eqref{complexphi4} are complex, one can expect that  the $1/N$ expansion  starts to ``work'' only for sufficiently large $N$, ($N
\gg 22$). Indeed, this seems to be the case for $4<d<6$:  the expansion coefficients in $1/N$ series are rather big.

\begin{figure*}[t]
\centerline{\includegraphics[width=0.90\textwidth]{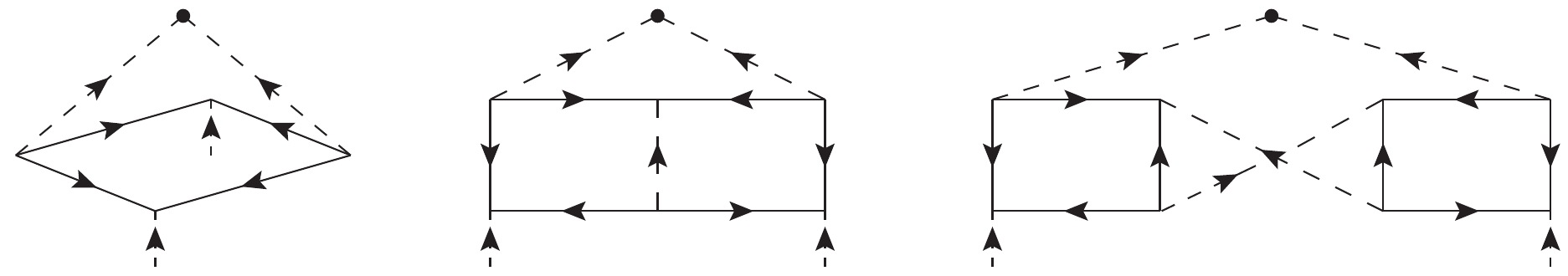}}
\caption{\sf  Diagrams for the operator $\sigma^2$.
\label{fig:diagsigma2}
}
\end{figure*}
\begin{figure*}[t]
\centerline{\includegraphics[width=0.720\textwidth]{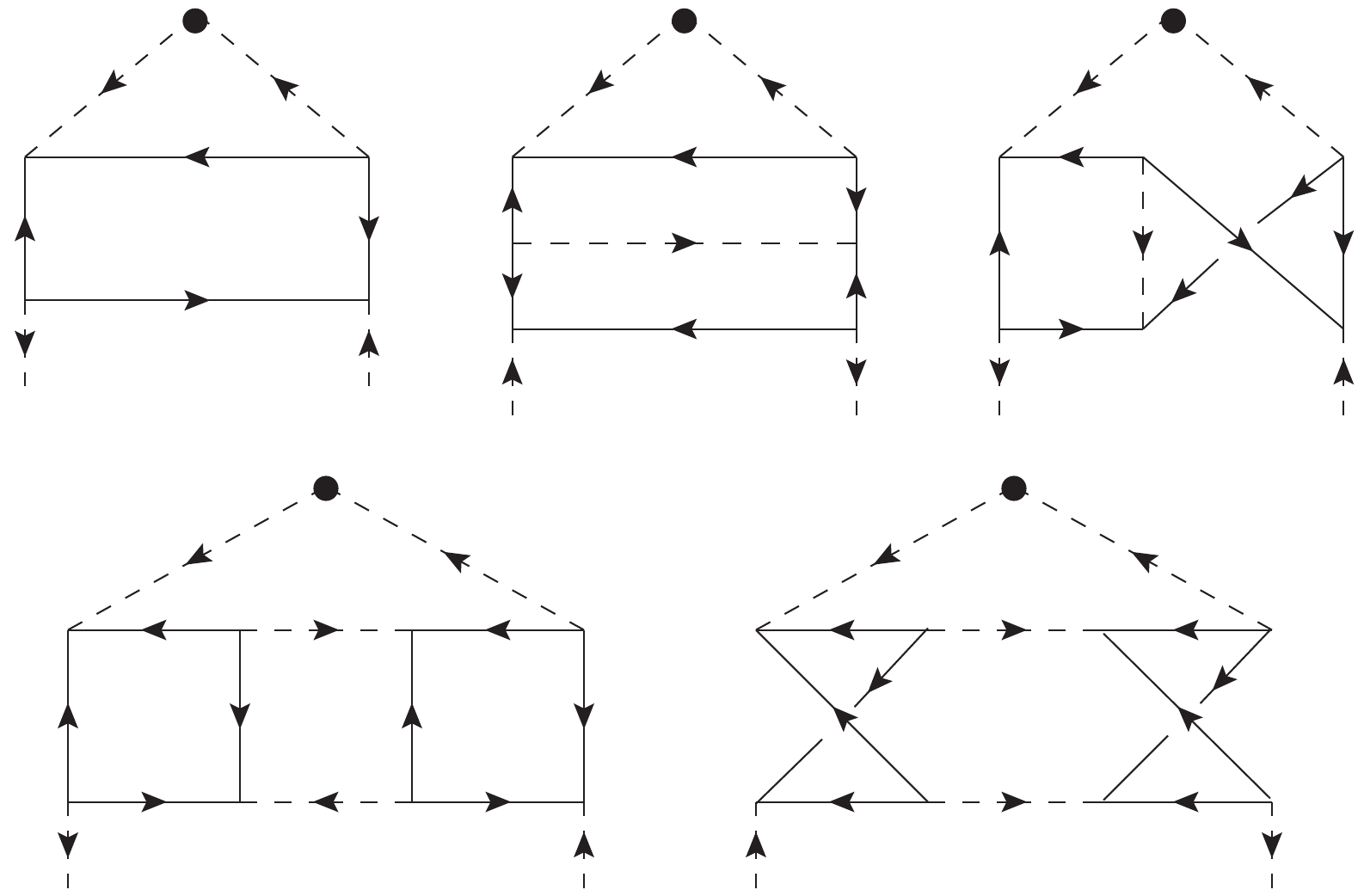}}
\caption{\sf  Diagrams for the operator $\sigma\bar\sigma$.
\label{fig:Sigmabar2}
}
\end{figure*}

\section{Six dimensional theory}\label{sect:lagd6}

More generally the six dimensional Lagrangian of (\ref{varphi31N}) lies within a larger theory if one removes the symmetry property of
(\ref{u1rotation}). The specific Lagrangian is
\begin{eqnarray}
L &=& \partial_\mu \bar{\varphi} \partial^\mu \varphi ~+~
\partial \bar{\sigma} \partial \sigma ~+~
\frac{g_1}{2} \sigma \varphi^2 
~+~
\frac{g_1}{2} \bar{\sigma} \bar{\varphi}^2 
\nonumber \\
&&
+~ \frac{g_2}{6} \sigma^3 ~+~ \frac{g_2}{6} \bar{\sigma}^3 ~,
\label{lagd6}
\end{eqnarray}
where we use $g_1$ and $g_2$ as the two  dimensionless couplings of (\ref{lagd6}) to avoid confusion with the earlier notation, and is the
natural extension of the non-chiral equivalent theory of
\cite{Fei:2014yja,Fei:2014xta,Gracey:2015tta, Borinsky:2021jdb}. 
The second interaction breaks the continuous $U(1)$ symmetry~\eqref{u1rotation} to $S_3$,
\begin{align}
\varphi\to e^{\pm i \pi/3} \varphi, && \sigma \to e^{\mp i 2\pi/3}\sigma
\end{align}
 The Lagrangian~\eqref{lagd6} is renormalizable in six dimensions. Therefore if we compute the renormalization group
functions of the key parameters of (\ref{lagd6}) and deduce various critical exponents in the large $N$ expansion they should be in
agreement with those provided in Section \ref{sect:largeN} and later sections. We have in fact carried out this exercise. In particular as
a first stage we used the {\sc Forcer} package of \cite{Ueda:2016yjm,Ruijl:2017cxj} and its extension to six dimensions
\cite{Gracey:2024mrw} to determine both $\beta$-functions, field anomalous dimensions and the mixing matrices of all dimension-two bilinear
scalar operators to {\em four} loops in the $\MSbar$ scheme. The complete set of expressions are provided in Appendix \ref{app:rged6} where
we follow the conventions of the calculation of \cite{Gracey:2015tta}. Central to these computations was the use of the symbolic
manipulation language {\sc Form}, \cite{Vermaseren:2000nd,Davies:2026cci}.

Aside from the standard internal checks on our high loop computations, the main
check on the results rests in the connection with the large $N$ critical
exponents computed in Section \ref{sect:largeN}. For (\ref{lagd6}) this is not
straightforward. As is invariably the case for theories with two or more
couplings there is more than one solution to the fixed point equations
$\beta_i(g_1,g_2)$~$=$~$0$ for $i$~$=$~$1$ and $2$. One lies on the $g_1$-axis
whence the Lagrangian of (\ref{lagd6}) reduces to that of (\ref{varphi31N})
while the other has both critical couplings as non-zero. It is important to
view this situation in perspective. If instead we had commenced our analysis of
$O(N)$ cubic theories in six dimensions by complexifying the real scalar fields
of the Lagrangian of \cite{Fei:2014yja,Fei:2014xta,Gracey:2015tta} to produce
(\ref{lagd6}) then a critical point of the  analysis would produce two distinct
critical points. One would have two non-zero critical couplings while the other
would relate to the Lagrangian of (\ref{varphi31N}). In this instance
(\ref{lagd6}) would be termed as having an emergent symmetry,
$O(N)$~$\otimes$~$U(1)$, in modern parlance at that fixed point.

In relation to this emergent symmetry fixed point we have computed the
$\varepsilon$ expansion of the exponents derived from the four loop
renormalization group functions in $d$~$=$~$6$~$-$~$2\varepsilon$ dimensions.
The expressions are recorded in Appendix \ref{app:rged6}. Expanding these in
powers of $1/N$ reproduces the $\varepsilon$ expansion of the large $N$
exponents of Section \ref{sect:largeN}. For instance the critical couplings are
found from (\ref{betad6}) leading to
\begin{widetext}
\begin{eqnarray}
{g_1^*}^2 &=&
- \frac{12 \varepsilon}{N}
+ \left[
48 \varepsilon
- 176 \varepsilon^2
+ \frac{772}{3} \varepsilon^3
- \frac{3172}{27} \varepsilon^4
\right] \frac{1}{N^2}
\nonumber \\
&&
+ \left[
- 192 \varepsilon
+ 208 \varepsilon^2
- \frac{64708}{3} \varepsilon^3
- 1728 \zeta_3 \varepsilon^3
+ \frac{3134432}{27} \varepsilon^4
- 69120 \zeta_5 \varepsilon^4
- 1728 \zeta_4 \varepsilon^4
+ 19008 \zeta_3 \varepsilon^4
\right] \frac{1}{N^3}
\nonumber \\
&& +~ O( \varepsilon^5,1/N^4 )
\label{critccd6}
\end{eqnarray}
\end{widetext}
with ${g_2^*}^2$~$=$~$0$. This solution has parallels with the $O(N)$ theory of
(\ref{actlargen}) discussed in \cite{Gracey:2021yvb} where the chiral
properties simplify the large $N$ analysis. Using (\ref{critccd6}) the large
$N$ expansion of the field anomalous dimensions of (\ref{lagd6}) lead to the
exponents
\begin{widetext}

\begin{eqnarray}
\hat{\eta}_\varphi &=&
\left[
4 \varepsilon
- \frac{22}{3} \varepsilon^2
- \frac{13}{9} \varepsilon^3
+ \frac{1}{54} \varepsilon^4
+ 8 \zeta_3 \varepsilon^4
\right] \frac{1}{N}
+ \left[
- 16 \varepsilon
+ \frac{308}{3} \varepsilon^2
- \frac{1270}{9} \varepsilon^3
- \frac{1148}{27} \varepsilon^4
- 128 \zeta_3 \varepsilon^4
\right] \frac{1}{N^2}
\nonumber \\
&&
+ \left[
64 \varepsilon
- 304 \varepsilon^2
+ 7120 \varepsilon^3
- \frac{1155188}{27} \varepsilon^4
+ 1248 \zeta_3 \varepsilon^4
\right] \frac{1}{N^3} ~+~ O\left( \frac{1}{N^4} \right)
\nonumber \\
\hat{\eta}_\sigma &=&
\varepsilon
+ \left[
- 4 \varepsilon
+ \frac{22}{3} \varepsilon^2
+ \frac{13}{9} \varepsilon^3
- \frac{1}{54} \varepsilon^4
- 8 \zeta_3 \varepsilon^4
\right] \frac{1}{N}
+ \left[
16 \varepsilon
+ \frac{124}{3} \varepsilon^2
+ \frac{14446}{9} \varepsilon^3
- \frac{119920}{27} \varepsilon^4
+ 128 \zeta_3 \varepsilon^4
\right] \frac{1}{N^2}
\nonumber \\
&&
+ \left[
- 64 \varepsilon
- 848 \varepsilon^2
- 18064 \varepsilon^3
+ \frac{3243476}{27} \varepsilon^4
+ 102432 \zeta_3 \varepsilon^4
\right] \frac{1}{N^3} ~+~ O( \varepsilon^5, 1/N^4 )
\end{eqnarray}

\end{widetext}
where $\hat{\eta}_\varphi$~$=$~$2 \hat{\gamma}_\varphi(g_1^*,0)$ and we have denoted quantities corresponding to the six dimensional theory
with hats.

One remaining large $N$ comparison resides in the anomalous dimensions of the scalar bilinear operators of (\ref{lagd6}). This is a more
involved exercise in six dimensions compared to four in that there are two sets of scalar fields $\{\varphi^a,\bar{\varphi}^a\}$ and
$\{\sigma,\bar{\sigma}\}$ leading to the four isoscalar operators
\begin{align}
{\cal O}_1= \half \varphi^2, 
&&
{\cal O}_2 = \half \sigma^2, &&
{\cal O}_3 = \bar{\varphi} \varphi,&&
{\cal O}_4 = \bar{\sigma} \sigma.
\label{opd6def}
\end{align}
The operators ${\cal O}_{1,2}$ (${\cal O}_{3,4}$) will mix under renormalization, leading to a $4$~$\times$~$4$ block diagonal
mixing matrix of anomalous dimensions denoted by $\hat{\gamma}_{ij}(g_1,g_2)$.
(We have not included the pair $\{ \half \bar{\varphi}^2, \half \bar{\sigma}^2 \}$
since their anomalous dimensions are the same as the first pair of (\ref{opd6def}).)
 The four loop
$\MSbar$ elements of $\hat{\gamma}_{ij}(g_1,g_2)$ are presented in Appendix \ref{app:rged6} and it is a simple matter to compute
$\hat{\gamma}_{ij}(g^*_1,g^*_2)$ at the Wilson-Fisher critical point (\ref{critccd6}). While there are eight non-zero entries in the
critical mixing matrix there are not the same number of large $N$ exponents to compare to. In fact the relevant quantities are the
eigenexponents of the mixing matrix. Therefore we have first computed the eigenvalues of $\hat{\gamma}_{ij}(g_1,g_2)$ to four loops and
then evaluated them at criticality to produce the four eigenexponents $\hat{\eta}_{\{12\}}^\pm$ and $\hat{\eta}_{\{34\}}^\pm$ where the
subscripts represent the two mixing matrix partitions and $\pm$ refers to the sign of the discriminant in the solution of the quadratic
characteristic equation for the eigenvalues. The large $N$ expansion of all four to $O(\varepsilon^4)$ is
\begin{widetext}
\begin{eqnarray}
\hat{\eta}_{\{12\}}^+ &=&
\varepsilon
+ \left[
- 4 \varepsilon
- \frac{86}{3} \varepsilon^2
+ \frac{607}{9} \varepsilon^3
+ \frac{269}{54} \varepsilon^4
- 8 \zeta_3 \varepsilon^4
\right] \frac{1}{N}
\nonumber \\
&&
+ \left[
16 \varepsilon
+ \frac{988}{3} \varepsilon^2
- \frac{7586}{9} \varepsilon^3
+ \frac{24800}{27} \varepsilon^4
- 7648 \zeta_3 \varepsilon^4
\right] \frac{1}{N^2} ~+~ O( \varepsilon^5, 1/N^3 )
\nonumber \\
\hat{\eta}_{\{12\}}^- &=&
\left[
2 \varepsilon
- \frac{11}{3} \varepsilon^2
- \frac{13}{18} \varepsilon^3
+ \frac{1}{108} \varepsilon^4
+ 4 \zeta_3 \varepsilon^4
\right] \frac{1}{N}
+ \left[
- 8 \varepsilon
- \frac{62}{3} \varepsilon^2
- \frac{7223}{9} \varepsilon^3
+ \frac{59960}{27} \varepsilon^4
- 64 \zeta_3 \varepsilon^4
\right] \frac{1}{N^2} ~+~ O( \varepsilon^5, 1/N^3 )
\nonumber \\
\hat{\eta}_{\{34\}}^+ &=&
\varepsilon
+ \left[
32 \varepsilon
- \frac{284}{3} \varepsilon^2
+ \frac{562}{9} \varepsilon^3
- \frac{41}{27} \varepsilon^4
+ 64 \zeta_3 \varepsilon^4
\right] \frac{1}{N}
\nonumber \\
&&
+ \left[
- 1568 \varepsilon
+ \frac{24100}{3} \varepsilon^2
- \frac{69866}{9} \varepsilon^3
- 864 \zeta_3 \varepsilon^3
- \frac{398416}{27} \varepsilon^4
+ 51840 \zeta_5 \varepsilon^4
- 1296 \zeta_4 \varepsilon^4
- 59920 \zeta_3 \varepsilon^4
\right] \frac{1}{N^2}
\nonumber \\
&& +~ O( \varepsilon^5, 1/N^3 )
\nonumber \\
\hat{\eta}_{\{34\}}^- &=&
\left[
- 40 \varepsilon
+ \frac{208}{3} \varepsilon^2
+ \frac{88}{9} \varepsilon^3
+ \frac{304}{27} \varepsilon^4
- 80 \zeta_3 \varepsilon^4
\right] \frac{1}{N}
\nonumber \\
&&
+ \left[
1600 \varepsilon
- \frac{23360}{3} \varepsilon^2
+ \frac{62728}{9} \varepsilon^3
+ \frac{112280}{27} \varepsilon^4
+ 12800 \zeta_3 \varepsilon^4
\right] \frac{1}{N^2} ~+~ O( \varepsilon^5, 1/N^3 )
\end{eqnarray}
\end{widetext}
and they correspond to the anomalous dimensions of the operators ${\cal O}_2$,
${\cal O}_1$, ${\cal O}_4$ and ${\cal O}_3$ respectively. More specifically
with reference to the notation of other sections the relations are
\begin{eqnarray}
\hat{\eta}_{\{12\}}^+ &=& \half \gamma_{\sigma^2} ~~,~~
\hat{\eta}_{\{12\}}^- ~=~ \half \eta + \half \kappa \nonumber \\
\hat{\eta}_{\{34\}}^+ &=& \gamma_{\bar{\sigma} \sigma} ~~,~~
\hat{\eta}_{\{34\}}^- ~=~ -~ \half \gamma_{{\cal O}} ~.
\end{eqnarray}
The relation of the exponent $\hat{\eta}_{\{12\}}^-$, corresponding to the operator $\half \varphi^a \varphi^a$, to the sum of $\eta$ and
$\kappa$ may initially appear peculiar. However it is a consequence of the scaling behaviour of the $\sigma \varphi^2$ vertex in the
universal Lagrangian. Renormalizing this vertex at criticality is equivalent to inserting the operator itself in the Green function with
two external $\varphi$ fields. Therefore the agreement of the large $N$ exponent with six-dimensional four-loop perturbation theory is a
useful check on the latter computation especially as it derives from an operator mixing matrix.

We complete the dimension-two operator analysis by computing the anomalous dimension of one other operator of interest. In particular it is
the first of a set of operators ${\cal O}_{(s)}$ which are symmetric and traceless in its flavour indices with $s$ denoting the number of
$\varphi^a$ fields in the operator. The benefit of the flavour index structure is that the $s$~$=$~$2$ operator does not mix with the other
dimension-two operators. So it was a straightforward task to evaluate the anomalous dimension in six dimensions and deduce its large $N$
expansion to $O(1/N^3)$ at (\ref{critccd6}) to four loops. We found
\begin{widetext}
\begin{eqnarray}
\hat{\eta}_{{\cal O}_{(2)}} &=&
\left[
4 \varepsilon
- \frac{22}{3} \varepsilon^2
- \frac{13}{9} \varepsilon^3
+ \frac{1}{54} \varepsilon^4
+ 8 \zeta_3 \varepsilon^4
\right] \frac{1}{N}
+ \left[
- 16 \varepsilon
- \frac{124}{3} \varepsilon^2
+ \frac{1106}{9} \varepsilon^3
+ \frac{3280}{27} \varepsilon^4
- 128 \zeta_3 \varepsilon^4
\right] \frac{1}{N^2}
\nonumber \\
&&
+ \left[
64 \varepsilon
+ 848 \varepsilon^2
- 2672 \varepsilon^3
- \frac{537428}{27} \varepsilon^4
- 19488 \zeta_3 \varepsilon^4
\right] \frac{1}{N^3} ~+~ O ( \varepsilon^5, 1/N^4 ) ~.
\end{eqnarray}
\end{widetext}
Comparing the $\varepsilon$ expansion near six dimension of this large $N$
exponent and those of the other four operators with the exponents determined
directly in $d$-dimensions in the next section we find exact and reassuring
agreement.

Finally we complete the section by returning to the other critical point where
both fixed point couplings are non-zero. In this instance their structure is
different from those at the emergent symmetry point being
\begin{widetext}
\begin{eqnarray}
{g_1^*}^2 &=&
-~ 2 \varepsilon
+ \left[
2 N^2
+ 10 N
- \frac{274}{9}
\right] \varepsilon^2
+ \left[
\frac{6740}{9} N
- \frac{302}{9} N^2
- \frac{56437}{54}
- 72 N^3
- 24 \zeta_3
- 4 N^4
+ 8 \zeta_3 N
\right] \varepsilon^3
\nonumber \\
&&
+ \left[
\frac{1}{3} \zeta_4 N^2
+ \frac{28}{3} \zeta_4 N
+ \frac{1120}{3} \zeta_5 N
+ \frac{22208}{9} \zeta_3 N
+ \frac{7705049}{162} N
+ 10 N^6
+ 28 \zeta_3 N^4
+ 310 N^5
+ 1972 N^4
- \frac{30586291}{729}
\right. \nonumber \\
&& \left. ~~~~
- \frac{747205}{162} N^3
- \frac{126613}{9} N^2
- \frac{28472}{9} \zeta_3
- \frac{3682}{9} \zeta_3 N^2
- \frac{2240}{3} \zeta_5
- \frac{1154}{9} \zeta_3 N^3
- \frac{160}{3} \zeta_5 N^2
- \frac{76}{3} \zeta_4
- \frac{1}{3} \zeta_4 N^3
\right] \varepsilon^4
\nonumber \\
&& +~ O(\varepsilon^5) ~,
\nonumber \\
{g_2^*}^2 &=&
\left[
2 N
- 4
\right] \varepsilon
+ \left[
\frac{346}{9} N
- \frac{332}{9}
- 18 N^2
- 2 N^3
\right] \varepsilon^2
\nonumber \\
&&
+ \left[
\frac{2033}{9} N^3
- 1191 N^2
+ \frac{69061}{54} N
- \frac{21913}{27}
- 32 \zeta_3
- 12 \zeta_3 N^2
+ 4 N^5
+ 4 \zeta_3 N^3
+ 24 \zeta_3 N
+ 88 N^4
\right] \varepsilon^3
\nonumber \\
&&
+ \left[
\frac{800}{3} \zeta_5 N^3
+ \frac{3902}{3} \zeta_3 N^3
+ \frac{10088}{3} \zeta_3 N
+ \frac{60241}{54} N^4
+ \frac{2640821}{81} N^3
+ \frac{32537221}{729} N
- \frac{15721556}{729}
- \frac{3468691}{54} N^2
\right. \nonumber \\
&& \left. ~~~~
- \frac{9976}{3} \zeta_3 N^2
- \frac{7232}{3} \zeta_3
- \frac{2560}{3} \zeta_5
- \frac{1280}{3} \zeta_5 N^2
- \frac{278}{3} \zeta_3 N^4
- \frac{160}{3} \zeta_5 N^4
- 2973 N^5
- 350 N^6
- 40 \zeta_3 N^5
- 32 \zeta_4
\right. \nonumber \\
&& \left. ~~~~
- 16 \zeta_4 N^2
- 10 N^7
+ \zeta_4 N^4
+ 3 \zeta_4 N^3
+ 28 \zeta_4 N
+ 640 \zeta_5 N
\right] \varepsilon^4 ~+~ O(\varepsilon^5) ~.
\end{eqnarray}
\end{widetext}
It is clear from these expressions that neither are amenable to a large $N$
analysis. Instead the $\varepsilon$ coefficients of the critical couplings
$g_1^2$ and $g_2^2$ at $L$ loops in the expansion near six dimension are
polynomials of degree $2(L-1)$ and $(2L+1)$ respectively. To give an insight
into the analytic structure at criticality we record the critical couplings and
field anomalous dimensions
\begin{eqnarray}
\hat{\eta}_\varphi &=& \frac{2}{3} \varepsilon
+ \frac{28}{3} \varepsilon^2
+ \frac{9226}{27} \varepsilon^3
+ \left[
\frac{2384}{3} \zeta_3
+ \frac{3380281}{243}
\right] \varepsilon^4 \nonumber \\
&& +~ O(\varepsilon^5) ~, \nonumber \\
\hat{\eta}_\sigma &=&
\frac{1}{3} \varepsilon
+ \frac{8}{3} \varepsilon^2
+ \frac{1772}{27} \varepsilon^3
+ \left[
\frac{448}{3} \zeta_3
+ \frac{434342}{243}
\right] \varepsilon^4
\nonumber \\
&& +~ O(\varepsilon^5)
\end{eqnarray}
in the $N$~$\to$~$0$ replica limit.

\section{$1/N$ analysis of low dimensional operators}\label{sect:LDO}
After discussing the critical properties of the corresponding four- and six-dimensional models, let us return to the framework of the $1/N$ expansion and extend the analysis carried out in Section~\ref{sect:largeN} beyond the basic critical exponents.
In this section we present results for the critical dimensions of some low dimension operators  in the first  orders of $1/N$ expansion.

\paragraph{Operator $\mathcal{O} = \sum_a \varphi^a\bar{\varphi}^a$:}

First, we consider  the
scalar operator  $\mathcal{O}$. The critical dimension of this operator takes the form
\begin{align}
\Delta_\mathcal{O} &= 2\mu-2 +\frac{\eta_1}{N}\gamma_{\mathcal{O}}^{(1)}  + \frac{\eta_1^2}{N^2}\gamma_{\mathcal{O}}^{(2)}
    +   O\left(\frac1{N^3}\right),
\end{align}
where
\begin{flalign}
\gamma_{\mathcal{O}}^{(1)} &=\frac{2(\mu-1)(2\mu-1)}{2-\mu},
\notag\\
\gamma_{\mathcal{O}}^{(2)} & =\frac{(2\mu-1)}{(\mu-2)^2}\Biggl(-{4(\mu-1)(\mu^2-\mu-1)} B_2
\notag\\
&+\frac{4\mu^5-20\mu^4+31\mu^3-11\mu^2-10\mu+4}{\mu(\mu-2)}
\Biggr).
\end{flalign}
At $d=3,5$ one gets
\begin{align}
\Delta_\mathcal{O}(d=3) &= 1 + { 1.08 }/N + {1.56}/N^2 +O(1/N^3),
\notag\\
\Delta_\mathcal{O}(d=5) &=3 - { 10.4 }/N - {64.4}/N^2 +O(1/N^3).
\end{align}

\paragraph{Operators $\sigma^2$ and $\sigma\bar{\sigma}$:}

The next two operators we consider are the operators $\sigma^2$ and  $\sigma\bar\sigma$. The latter is an $U(1)$ scalar
while the former is charged with respect to the $U(1)$ group.
Both operators are multiplicatively renormalized
\begin{align}
\big[\sigma^2\big] = Z_{\sigma^2} \sigma^2, &&
  \big[\sigma\bar\sigma\big] = Z_{\sigma\bar\sigma} \sigma\bar\sigma\,.
\end{align}
The diagrams for the operators $\sigma^2$ and $\sigma\bar\sigma$ are shown in Fig.~\ref{fig:diagsigma2} and Fig.~\ref{fig:Sigmabar2}, respectively.
For example, there is one diagram at order $1/N$  and two diagrams at order
$1/N^2$ as well as  diagrams with self-energy (SE) insertions into the diagram of order $1/N$.

For the  critical dimensions we obtain
\begin{align}
  \label{eq:delta-sigma-square}
\Delta_{\sigma^2} &= 4 +\frac{\eta_1}{N}\gamma_{\sigma^2}^{(1)}  + \frac{\eta_1^2}{N^2}\gamma_{\sigma^2}^{(2)}
    +   O\left(\frac1{N^3}\right),
    \notag\\
\Delta_{\sigma\bar\sigma} &= 4 +\frac{\eta_1}{N}\gamma_{\sigma\bar\sigma}^{(1)}  + \frac{\eta_1^2}{N^2}\gamma_{\sigma\bar\sigma}^{(2)}
    +   O\left(\frac1{N^3}\right).
\end{align}
Here
\begin{align}
\gamma_{\sigma^2}^{(1)} &= -2\left(1 +\frac{\mu(3-\mu)(2\mu-3)}{\mu-2}\right) \,,
\notag\\
\gamma_{\sigma\bar\sigma}^{(1)} &= -2 \Big(1 - \mu(2\mu-3)\Big) \,,
\end{align}
and~\footnote{Here we use the notation $\gamma^{(2)}_{\sigma} = \gamma_{\sigma, 2}/\eta_1^2$.}
\begin{subequations}
\begin{align}
\gamma_{\sigma^2}^{(2)} &=2\gamma_\sigma^{(2)} +\frac{2\mu(2\mu-3)}{\mu-2}\Biggl\{16(2\mu-3)/\eta_1
\notag\\
&\quad
+\frac32\mu(\mu-1)(\mu-3) C(1)
\notag\\
&\quad
+\mu\left(2\mu^2-7\mu+8-\frac1{\mu-2}\right) B_3
\notag\\
&\quad
- 4\mu^3 + 18 \mu^2 - 15\mu -14 -\frac4{\mu-1}-\frac{22}{\mu-2}
\notag\\
&\quad
-\frac{10}{(\mu-2)^2} -\frac{3}{2\mu-3}\Biggr\},
\\[2mm]
\gamma_{\sigma\bar\sigma}^{(2)} &=2\gamma_\sigma^{(2)}  +\frac{32\mu(\mu-2)(2\mu-3)^2}{\eta_1 (\mu-3)^2}
\notag\\
&\quad
+\frac{4\mu^2(\mu-1)(2\mu-3)}{(\mu-2)(\mu-3)}\biggl\{C_3 -B_3^2-\frac34\frac{7\mu-9}{2\mu-3}C(1)
\notag\\
&\quad
+\!\left[\mu^2-\frac{7\mu}2+5  -\frac1{\mu-1}-\frac2{\mu-2} + \frac1{\mu-3}\right]\!B_3
\notag\\
&\quad
-\frac{3\mu^2}2
+ \frac{31\mu}4
- 11
-\frac{2}\mu
-\frac{3}{\mu-1}
+\frac1{(\mu-1)^2}
\notag\\
&\quad
-\frac1{4(\mu-2)}
+\frac{5}{4(\mu-2)^2}
-\frac1{2(\mu-3)}
+\frac1{2\mu-3}
\biggr\}.
\end{align}
\end{subequations}
These expressions agree with the results of four-loop perturbative calculations of the critical indices in $d=6-2\varepsilon$ dimensions.

In the integer dimensions $d=3,5$ one gets
\begin{align}
\Delta_{\sigma^2}(d=3) &=4\left( 1 - { 0.135 }/N + {0.864}/N^2 +\ldots\right),
\notag\\
\Delta_{\sigma^2}(d=5) &=4\left(1 - { 1.30 }/N - {1.63}/N^2 +\ldots \right),
\end{align}
and
\begin{align}
\Delta_{\sigma\bar\sigma}(d=3) &=4\left( 1 - { 0.135 }/N + \ldots \right) ,
\notag\\
\Delta_{\sigma\bar\sigma}(d=5) &=4\left(1 + { 0.86 }/N - {13.5}/N^2 +\ldots\right).
\end{align}
The scaling dimension $\Delta_{\sigma\bar\sigma}$ at order $1/N^2$ diverges when  $d\to 3$, and we discuss the origin of this divergence in Section~\ref{sect:d3lim}.

\paragraph{Operator $\varphi^{a_1}\ldots\varphi^{a_s} - \text{traces}$:}

We consider  the traceless symmetric operators, $$\mathcal O_{(s)}= \varphi^{a_1}\ldots\varphi^{a_s}-\text{traces}.$$ Their scaling
dimensions can be written as follows
\begin{figure}[t]
\centerline{\includegraphics[width=0.52\columnwidth]{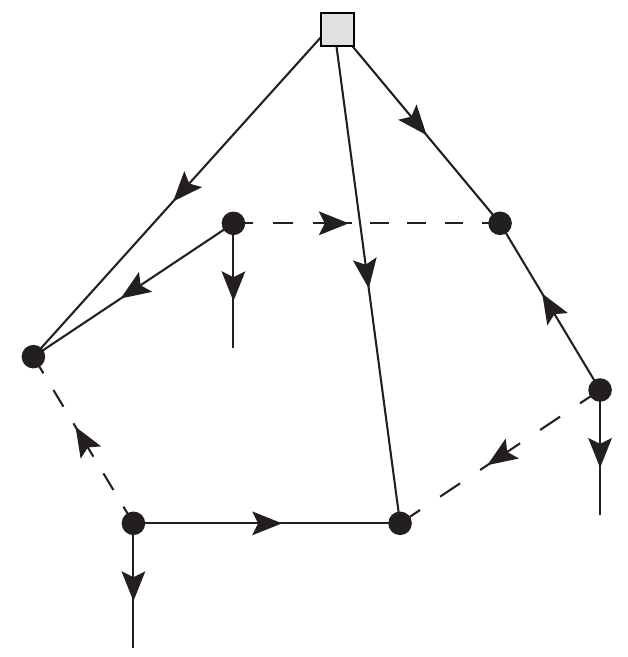}}
\caption{\sf The only diagram contributing to $\gamma_{3\text{P}}$.}
\label{fig:3to3}
\end{figure}
\begin{align}
\Delta_{(s)}&=s\Delta_\varphi
+C^s_2\,\gamma_{2\text{P}}
+C^s_3\,
\gamma_{3\text{P}} +\ldots,
\end{align}
where $C^s_m$ are the binomial coefficients and for the function $\gamma_{2\text{P}}$ we obtain
\begin{align}
\gamma_{2\text{P}}&=-\frac{\eta_1^2}{N^2}\frac12\frac{\mu^2(\mu-1)}{(\mu-2)^3}\Biggl\{1+
  \frac{\eta_1}{N}
 	\Big[2B_2-3\mu(\mu-1)C(1)
\notag\\
&\quad
 +2\mu+5+\frac{9}{\mu-2}+\frac{4}{(\mu-2)^2}\Big]
 \Biggr\}
+ O\left({ N^{-4} }\right)\,.
\end{align}
This result can be read from the corresponding subset of diagrams (without a $\varphi$ loop that includes the operator insertion) in Appendix~\ref{app:vertex-corrections}.
For the $\gamma_{3\text{P}}$ only one diagram (see Fig.~\ref{fig:3to3}) contributes
\begin{align}
\gamma_{3\text{P}} &= -\frac{\eta_1^3}{N^3}\frac32 \frac{\mu^3(\mu-1)^2}{(\mu-2)^4(2\mu-3)} C(1)
+ O\left(N^{-4}\right).
\end{align}
This term diverges as $d \to 3$, and we discuss this problem in the next section.

\section{Limit $d \to 3$\label{sect:d3lim}}
\begin{figure*}[t]
\centerline{\includegraphics[width=0.890\linewidth]{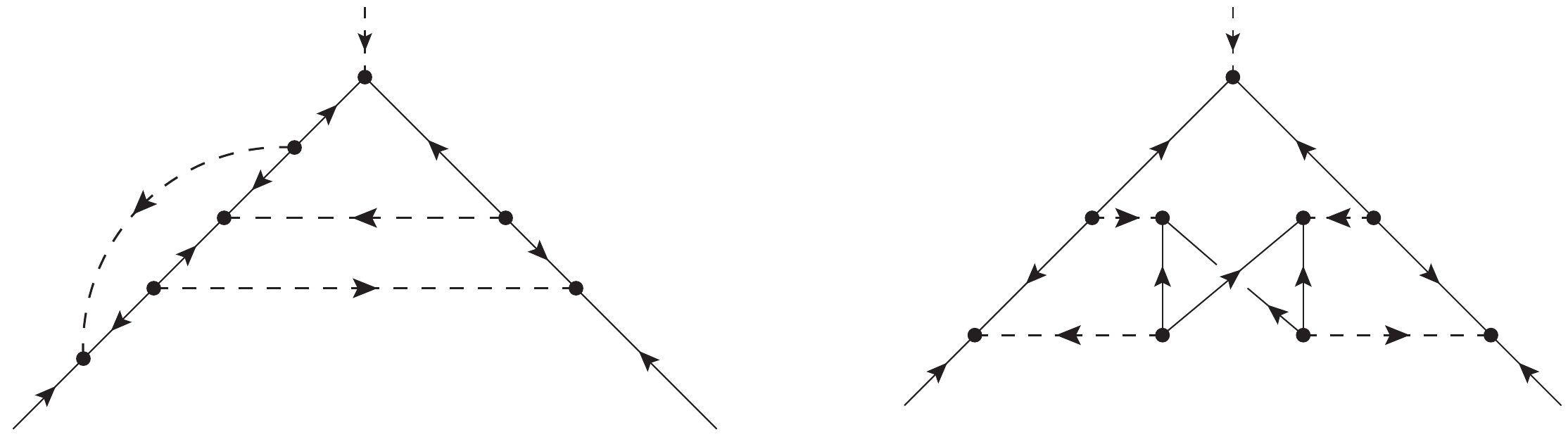}}
\vskip 5mm
\centerline{\includegraphics[width=0.990\linewidth]{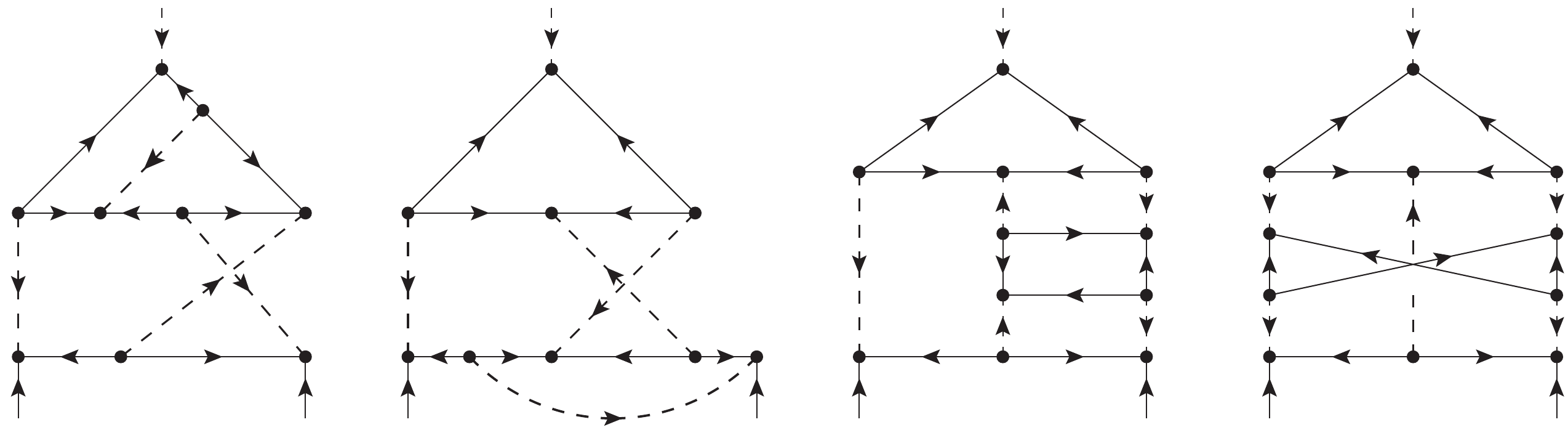}}
\caption{\sf  Vertex correction diagrams at order $1/N^3$.
\label{fig:vertexN3}
}
\end{figure*}

We have found several instances of divergent critical dimensions in the limit $d \to 3$. In particular, we have
\begin{align}
\Delta_{\sigma\bar\sigma}(d) = -\frac{256}{3\pi^4 N^2}\frac1{ d-3} + O(1, N^{-3})\,.
\end{align}
\begin{equation}
  \label{eq:delta-sigma-div}
  \Delta_{\sigma}(d) = \dfrac{2048}{\pi^6N^3}\dfrac{1}{d - 3} + O(1, N^{-4}),
\end{equation}
\begin{equation}
  \label{eq:gammaABC-div}
  \Delta_{(3)}(d) = \dfrac{128}{\pi^4 N^3}\dfrac{1}{d - 3} + O(1, N^{-4}).
\end{equation}
In this section we discuss the possible origin of these singularities and suggest ways to improve the results of the naive $1/N$ expansion.
\\[2mm]

Let us start with the case of the operator $\sigma\bar{\sigma}$. We believe that the appearance of the pole  is caused by  an abrupt change in the operator mixing structure at $d = 3$ compared to the case of arbitrary
$d$. In general $d$, the operator $\sigma\bar\sigma$ is multiplicatively renormalizable, while in $d=3$ it can mix with the operators of the
canonical dimension four: $\{(\varphi\partial_\mu \bar\varphi)^2,
(\partial_\mu(\varphi\bar\varphi))^2,(\varphi\bar\varphi)^4,\sigma\varphi^2(\varphi\bar\varphi),\ldots\}$. Renormalizing this set of
operators strictly in three-dimensional space yields a non-trivial mixing matrix. Its diagonalization leads to a set of anomalous
dimensions, which are, of course, finite.

In the $d$-dimensional theory these operators do not mix since they have different canonical dimensions. Nevertheless, the diagrams in the
second row in Fig.~\ref{fig:Sigmabar2} contain a subdiagram (obtained by cutting a diagram in two through the $\varphi$ lines) which
starts to diverge in $d=3$. Namely, one finds that these diagrams in $d$ dimensions take the form
\begin{align}
D\sim \frac1{\Delta}\times\frac1{d-3+3\Delta}\times \text{regular terms}.
\end{align}
Thus, for $d \neq 3$, this diagram has a simple  $\Delta$ pole  with a residue that diverges at $d = 3$, while for $d=3$ the same diagram
has a double pole in $\Delta$ which corresponds to a divergent subdiagram describing $\sigma\bar\sigma \mapsto (\varphi\partial_\mu
\bar\varphi)^2, (\partial_\mu(\varphi\bar\varphi))^2,\ldots$ mixing.

The singular behavior of anomalous dimensions in the $d\to 3$ limit requires the resummation of terms of the form $1/(N(d-3))^k$. It can be
done with the help of the procedure outlined in Ref.~\cite{Manashov:2026tcd} where all details can be found.

The absence of a pole in the anomalous dimension of the $\sigma^2$ operator has the following explanation. In $d=3$  this operator can mix with
the  operator $\mathcal O=\bar{\varphi}^2 \partial^2 \bar{\varphi}^2$ and total-derivative operators.  Since $\bar{\varphi}^2\sim \delta
S/\delta\bar{\sigma}$, the operator $\mathcal O$ is an equation-of-motion (EOM) operator. It means that, when calculating the anomalous dimension $\gamma_{\sigma^2}$, one can
neglect the mixing, and $\gamma_{\sigma^2}(d=3) =\lim_{d\to 3 }\gamma_{\sigma^2}(d)$~\footnote{This explains, by the way, the absence of
singularities in the anomalous dimension of the $\sigma^2$ operator in the NLS and Gross-Neveu models.}.

It is evident that this is a rather special case and that, in the general case,  the mixing pattern in $d=3$ and $d\neq 3$ will be
different. Whenever it happens, we expect that the anomalous dimension $\gamma_{ik}(d)$ will have singularities at $d\to3$. It holds true
for both bosonic and fermionic models.
\\[2mm]

Now let us consider a somewhat different mechanism of the appearance of divergences, specific to bosonic models. We see that the divergence in the three-particle term, $\gamma_{3\text{P}}$, see Eq.~\eqref{eq:gammaABC-div}, arises due to the hexagon subgraph in Fig.~\ref{fig:3to3}. The whole diagram is
superficially divergent in  a general $d$, while this subgraph carries an additional divergence at $d=3$. The same subgraph causes divergences in the last two diagrams in Fig.~\ref{fig:vertexN3} and contributes to~\eqref{eq:delta-sigma-div}.

This means that in $d=3$ the
model~\eqref{SR} has to be extended by adding the terms  $g_1 (\varphi\bar\varphi)^3$ and   $g_2 \varphi^2\bar\varphi^2
(\varphi\bar\varphi) $ to the action, see~\cite{Adzhemyan:2026whu,Jack:2026npe} for recent discussions of similar models. One could expect that for some (critical) values of the coupling constants ($g_k=g_k^*$), the extended
theory will enjoy scale and conformal invariance~\cite{Vasilev:2004yr}. It would be quite interesting to analyze this model in $d=3$ with
the conformal bootstrap technique~\cite{El-Showk:2012cjh,Poland:2018epd} in order to check that the corresponding CFT exists
nonperturbatively.

Singularities as $d\to 3$ may indicate  either the   absence of a physical model at $d=3$  or the need  to resum  divergent terms  of the
form ($1/(N(d-3))^k$) to obtain meaningful results. At present, neither of these possibilities can be ruled out.

\begin{figure*}[t]
\centerline{\includegraphics[width=0.90\textwidth]{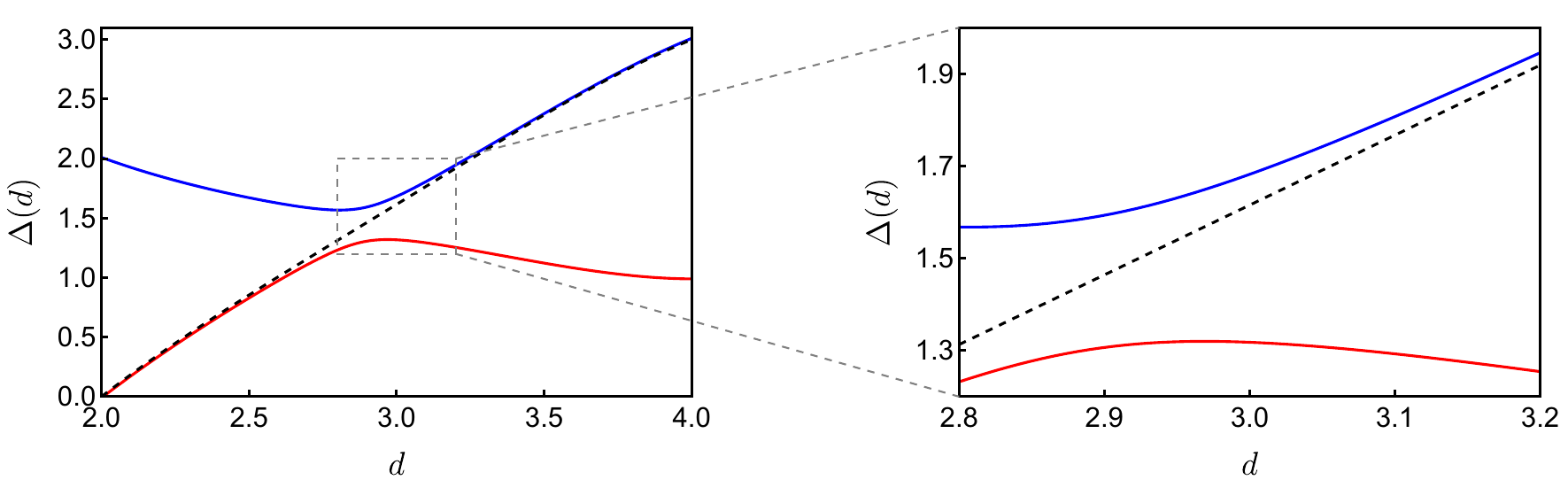}}
\caption{\sf Comparison of the resummed scaling dimension, $\overline{\Delta}(d)$, and
the naive perturbative result, $\Delta(d)$. The blue and red curves depict the two branches
of the square root in~\eqref{eq:abc-char-eq-3d}, while the black dashed line shows the
naive scaling dimension~\eqref{eq:abc-3d-naive}. The plot is made for $N = 5$.
\label{fig:abc-resummed}
}
\end{figure*}

Assuming that the ``exact'' scaling dimensions are, in general, smooth functions of the space-time dimension $d$, singularities in the
perturbative expansion can arise only near points where the canonical dimensions of the operators coincide; for a more detailed discussion,
see~\cite{Korchemsky:2015cyx,Caron-Huot:2022eqs}. It is important to note that the structure of the analytically continued theory might be
more complicated and that, in principle, not only local operators should be taken into consideration.

In particular, in the case of the operator $\mathcal{O}_{(s = 3)}$, there is no other
local operator that can mix with it, but the singularity can be explained by the presence
of the corresponding shadow trajectory. Consider the scaling dimension of the operator
$
\mathcal{O}_{(s = 3)}$,
$$
\Delta \equiv \Delta_{(3)} = \Delta_0 + \gamma_1/N +
\gamma_2/N^2 + \ldots
$$
and its shadow, $\widetilde{\Delta} = d - \Delta$. Their canonical
values at $d = 3$ are equal
\begin{equation}
  \Delta_0(d = 3) = \widetilde{\Delta}_0(d = 3) = \frac32.
\end{equation}
It is natural to assume that when $d \sim 3$, the scaling dimensions $\Delta$,
$\widetilde{\Delta}$ can be obtained by diagonalizing a certain $2\times 2$ matrix
(``effective Hamiltonian''). The corresponding characteristic equation then yields the
solution
\begin{equation}
  \label{eq:abc-char-eq-3d}
  \overline{\Delta}(d) = d/2 + \sqrt{(d - 3)^2 + \omega(d)},
\end{equation}
where
\begin{align}
  \omega(d) &= (d - 3)\dfrac{2\gamma_1}{N} + \dfrac{2(d - 3)\gamma_2 + \gamma_1^2}{N^2}
  \nonumber\\ &\quad + \dfrac{2(d - 3)\gamma_3 + 2\gamma_1\gamma_2}{N^3} + O(1/N^4)
\end{align}
and the square root is understood as an analytic function on a two-sheeted Riemann
surface.

Provided  the functions $\gamma_k$
are regular at $d = 3$, Eq.~\eqref{eq:abc-char-eq-3d} leads to the usual perturbative
expansion
\begin{equation}
  \label{eq:abc-3d-naive}
  \Delta(d = 3) = \frac32 + \dfrac{\gamma_1(3)}{N} + \dfrac{\gamma_2(3)}{N^2} + O(1/N^3).
\end{equation}
However,
if $\gamma_3$ develops a pole at $d = 3$,
\begin{align}
\gamma_3=r_3/(d-3) +\ldots,
\end{align}
 it results in a change in
~\eqref{eq:abc-3d-naive} already at order
$1/N^2$,
\begin{equation}
  \label{eq:abc-3d}
  \Delta(d = 3) = \frac32 + \dfrac{\gamma_1}{N} + \dfrac{\widebar \gamma_2}{N^2} + O(1/N^3),
\end{equation}
where
\begin{align}
\widebar\gamma_2=\gamma_2+ r_3/\gamma_1\simeq 0.85 +3.24\,.
\end{align}
One sees that the effect is quite significant.  Thus,  the $1/N$ expansion in $d=3$
is a bit tricky and depends on
the presence of singularities in higher-order coefficients.

The full behavior of Eq.~\eqref{eq:abc-char-eq-3d} in comparison to the naive perturbative
expansion~\eqref{eq:abc-3d-naive} is shown in Fig.~\ref{fig:abc-resummed}. We see that
$\Delta(d)$ and $\widetilde{\Delta}(d)$ get resolved at $d = 3$ into smooth curves, and
the branch of the square root corresponding to the physical operator $\mathcal{O}_{(s= 3)}$
is different for $2 < d < 3$ and $3 < d < 4$.

We can construct a similar resummation procedure for the basic field, $\sigma$, associating the divergence~\eqref{eq:delta-sigma-div} with
the intersection with  the scaling dimension of the operator $(\varphi\bar{\varphi})(\bar{\varphi}^2)$, carrying the same quantum numbers.
The details of these calculations are given in Appendix~\ref{app:gammaSigma-resum}.

At the end of this section, we discuss the conformal bootstrap approach, which is the most
powerful method for calculating the indices of fundamental fields or the critical dimensions of simple composite operators
~\cite{Vasiliev:1982dc,Gracey:1993kc,Vasiliev:1992wr,Vasiliev:1993ux}.  It is based on solving the Dyson equation for two- and three-point
functions with dressed propagators and vertices. For example, for the operator $\sigma\bar\sigma$, the equation takes the form
$V(N,u,\lambda)=1$, where $u$ (amplitude) is a known function of $\mu$, and $\lambda$ is the dimension of the operator $\sigma\bar\sigma$.
Namely,
\begin{align}
V= Nu^2 d_1(d,\eta,\kappa,\lambda) + N u^3 d_2(d,\eta,\kappa,\lambda) +\ldots
\end{align}
where $d_k$ is the value of the diagrams with dressed propagators and vertices. Assuming that $\eta$ and $\kappa$ are already known and
expanding all variables in a $1/N$ series, $\lambda =4+\delta\lambda$, $\delta\lambda=\lambda_1/N+\lambda_2/N^2+\ldots$, $\eta=\eta_1/N +
\eta_2/N^2+\ldots$ etc., one easily finds $\lambda_1$, $\lambda_2$.  However, as we have observed, some of the higher functions $d_k$ become
singular at $d=3$. Therefore, close to this point the equation takes the form
\begin{align}
\delta\lambda +\frac{\delta r}{d-3+\delta\lambda +\delta f} + \delta g =0,
\end{align}
which results in a quadratic equation for $\delta\lambda$. Let us note that if such a pole appears at order $1/N^{k}$, it will affect the
value of the critical index in $d=3$ at order $1/N^{k-1}$. In the model under consideration, the diagrams which diverge at $d\to 3$
appear at order $1/N^3$ (the last two diagrams in Fig.~\ref{fig:vertexN3}).  We expect that it will change  the value  of the index
$\eta_3$ in $d=3$.

In the ordinary NLS model, three of the so-called ``higher-graphs'' (diagrams (6,7,9) in Ref.~\cite{Vasiliev:1982dc}) have
hexagon-type divergent subgraphs. However, these diagrams remain finite in the limit $d \to 3$, which is probably related to the vanishing of
the correlator of three $\sigma$ fields in $d=3$,
 see Refs.~\cite{Petkou:1994ad,Goykhman:2019kcj,Chai:2021uhv}. Nevertheless, it cannot be excluded  that such diagrams appear in the next
 order, which can affect the value of the indices $\eta_3$ and $\kappa_2$ in $d=3$.

\section{Summary}\label{sect:summary}
We analyzed  the complex cubic model within  the $1/N$ expansion framework. This model can be considered as an extension of the
conventional NLS model. The peculiar feature of this model is that the number of diagrams in higher orders grows  much slower than in the
NLS model. It allowed us to calculate both basic indices $\eta$ and $\kappa$ with $1/N^3$ accuracy as well as the critical exponents of
several composite operators at orders $1/N^2$ and $1/N^3$.  Indeed this is the first time that the dimension of $\sigma$ has been extended
to $1/N^3$ in any model. We have verified that the results obtained within the $1/N$ expansion are
consistent with the corresponding $\epsilon$-expansion for models in dimensions $6-2\varepsilon$ and $4-2\epsilon$ belonging to the same
universality class.

Our main finding concerns the behavior of the indices in the $d\to 3$ limit. Namely, we observed that  in many cases the critical exponents
become singular  in this limit. There are two reasons for this. One is of a rather general nature, whereas the other is specific to bosonic
models. The first is related to the change in operator mixing between $d=3$ and general $d$. Since the canonical dimension of the field
$\varphi$ depends on $\mu$, $\dim\varphi=\mu-1$, while $\dim \sigma=2$, one can easily construct operators whose canonical dimensions
coincide in $d=3$ but differ for $d\neq 3$. It is easy to see that there are situations where the mixing matrix has a block-diagonal form
for an arbitrary $d$, whereas for $d=3$ there are non-zero off-diagonal blocks. Therefore, if the matrix elements were smooth functions of
$d$, this would lead to a discontinuity in the scaling dimensions (observable quantities). The singularities would not arise only  if the
mixing matrix in $d=3$ had a triangular form. Some more examples can be found in Ref.~\cite{Manashov:2026tcd} where this type of
singularities has been found in the  chiral Heisenberg-Yukawa (CHY) model~\cite{Zerf:2017zqi,Gracey:2018qba}.

In bosonic models, there is another source of singularities as $d \to 3$. Namely, the dimension $d=3$ is the so-called exceptional dimension
for the model under consideration~\cite{Vasilev:2004yr}. The model~\eqref{SR} is not closed under renormalization in $d=3$ because by power
counting the Green function involving three $\varphi$ and three $\bar\varphi$ fields  diverges. It means that in $d=3$ the model~\eqref{SR} has
to be extended to include two new interactions $ (\varphi\bar\varphi)^3$  and  $(\varphi\bar\varphi)\varphi^2\bar\varphi^2$. These new
$\Delta$ divergences in $d=3$ are closely related to the poles in anomalous dimensions in the $d\to 3$ limit. Indeed,  for $d \sim 3$, the
corresponding subgraphs yield a factor of $1/(d-3 + \# \Delta)$, which is singular at $d=3$ but remains finite for $d \neq 3$.

This type of singularity leads to the appearance of poles (of the $d-3$ type) in the anomalous dimensions of the basic field and the
operators whose mixing pattern remains unchanged at $d\to 3$.  Evidently such singularities must be resummed before making
predictions for three-dimensional indices. We discussed one approach to this problem in the previous section. If one is interested
in the critical dimensions of the basic fields only, the most promising technique will be the conformal bootstrap method.

\section*{Acknowledgment}
We are grateful to Sergey Derkachov for helpful discussions. The work of A.N.M. 
and L.A.S. has been supported by the ERC Advanced Grant 101095857 Conformal-EIC. J.A.G. thanks the University of Hamburg for hospitality where
part of this work was carried out and his work was supported by the STFC Consolidated Grant ST/X000699/1. For the purpose of open access,
the authors have applied a Creative Commons Attribution (CC-BY) licence to any Author Accepted Manuscript version arising.

\appendix
\section{Vertex correction diagrams \label{app:vertex-corrections}}
Here we present some details of the calculation of the scaling dimensions of the $\sigma$ field.
The vertex correction diagrams of order $1/N^2$ and $1/N^3$ are shown
in Fig.~\ref{fig:vertex2} and  Fig.~\ref{fig:vertexN3}, respectively.  They contribute to the index~$\kappa$, ($\gamma_\sigma=-\eta-\kappa$).
The contribution from the $1/N^2$ left (right) diagram in Fig.~\ref{fig:vertex2} plus SE insertions reads,
\begin{align}
\kappa_\text{left} &=-\frac{\xi^2}2
\frac{\mu^2(\mu-1)}{(\mu-2)^3}\left(1+ \xi\left(2B_2 + \frac{\mu-3}{\mu-2}\right)\right),
\\[2mm]
\kappa_\text{right} &=-
\xi^2 \frac{2\mu^2(\mu-1)(3-\mu)(2\mu-3)}{(\mu-2)^3}\times
\notag\\
&\quad \left(1 + 
\xi\,
\left( B_2 + 3 + \frac{2}{\mu-3}+\frac 2{2\mu-3}\right)\right),
\end{align}
where $\xi \equiv \eta_1/N$. The contributions from the diagrams $D_1, \ldots, D_6$ in Fig.~\ref{fig:vertexN3} read
\begin{align}
\kappa_{(1)} &=-\frac12\xi^3\frac{\mu^3(\mu-1)^2}{(\mu-2)^5}\,,
\\
\kappa_{(2)} &= \frac12 \kappa_{(3)}= \frac12 \kappa_{(4)}
\notag\\
&=-\frac12\xi^3\frac{\mu^3(\mu-1)^2}{(\mu-2)^5}\bigl[2\mu-3 -3(\mu-2)^2 C(1)\bigr],
\\
\kappa_{(5)} &= \xi^3\frac{4\mu^3(\mu-1)^2(2\mu-3)}{(\mu-2)^3}
\Biggl\{ 6C(1) -  C_3
+ B_3^2
\notag\\
&\quad
-\frac{2\mu-5}{\mu-2} B_3 -\frac{2\mu-3}{2(\mu-2)^2}
\Biggr\},
\\
\kappa_{(6)} &= -\xi^3\frac{2\mu^3(\mu-1)^2(2\mu-3)}{(\mu-2)^5}\Biggl\{ (\mu-2)\Biggl(
\frac13 D_3 + \frac13 B_3^3
\notag\\
&\quad
+ B_3 C_3 + 8 C(1) B_3 -3\widebar\Pi_1-2 \widebar{J}_1
\Biggr)
\notag\\
&\quad
+\frac32 C_3+\frac12 B_3^2
+14 C(1) +\frac{4B_3}{\mu-2} +\frac{5}{(\mu-2)^2}
\notag\\
&\quad
-\frac{4(2\mu-3)}{\eta_1\mu(\mu-1)}\left[5+2(\mu-2)^2C_3\right]
\Biggr\}.
\end{align}
The final result reads
\begin{equation}
  \kappa_3 = \kappa_{\text{left}} + \kappa_{\text{right}} + \sum_{i = 1}^6\kappa_{(i)}.
\end{equation}

All diagrams $D_1, \ldots, D_6$ are logarithmically divergent and have only surface divergence. One can choose two external vertices, $x,y=0$  and
integrate over all others. The answer for a diagram in coordinate space has the form
$$D_k= S_k(\Delta)/x^{2(\mu-n_k\Delta)},$$
where $n_k$ is the number of $\sigma$ lines in the diagram.
One needs to know only the leading term in the residues  $S_k(\Delta) =S_k(0) + O(\Delta)$. Thus, calculating the diagram (in coordinate
space) one can put $\Delta=0$ and use the star-triangle relation  for the triple vertex. For the diagrams $D_1, \ldots, D_5$ the calculation is
rather straightforward so we omit them and discuss only the last diagram. Choosing  left and right vertices in the upper triangle as
external ones and integrating over all others one finds that the problem is reduced to the calculation of the following diagram \vskip 3mm
\centerline{\includegraphics[width=0.55\linewidth]{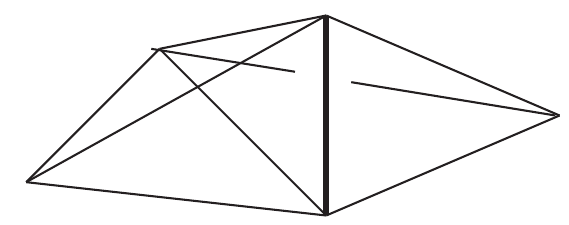}} \vskip 1mm \noindent where the bold line has the index $\gamma=d-4$ and all
other lines have the index $1$, ($D=\mathbf R/x^{2(4-\mu)}$). Namely,
$$
S_6(0) = C_\text{sym} \left(A^2(\mu) B(\mu)\right)^5 \left(\pi^\mu \frac{a(2)}{a^2(1)}\right)^6 \mathbf R
$$
where the symmetry factor $C_\text{sym}=1/4$ and $A(\mu)$ is the amplitude of the $ \varphi$ propagator $A(\mu) =a(1)/4\pi^\mu$.
To calculate $\mathbf R$, we shift index $\gamma\to d-4 -x$ and use the IBP relation to get
\begin{align}
\mathbf R(x)=\frac2x\Big(R_1(x)-R_2(x)\Big),
\end{align}
where the diagrams $R_1$ and $R_2$ are shown below
\vskip 2mm
\centerline{\includegraphics[width=0.98\linewidth]{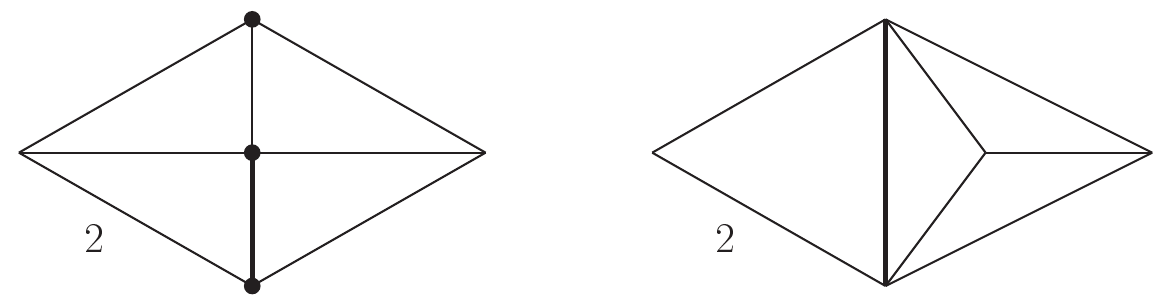}}
The bold line has the index $d-4-x$. By the tetrahedron identity, $R_1(x)=R_2(-x)$, hence it is enough to  calculate $R_2(x)$ with $O(x)$ accuracy.

Let us define a diagram $Z(x)$ by changing the index  $2 \to 1$ in $R_2(x)$. Applying $z\partial_z$ to the external vertex, one gets
\begin{align}
R_2(x)=(2-\mu-x)Z(x) + D^{(1,d-4-x,1,1)}_{(2,1,1)},
\end{align}
where $D^{(a_1,\ldots,a_{n+1})}_{(b_1,\ldots,b_{n})}$ is the following diagram
\centerline{\includegraphics[width=0.57\linewidth]{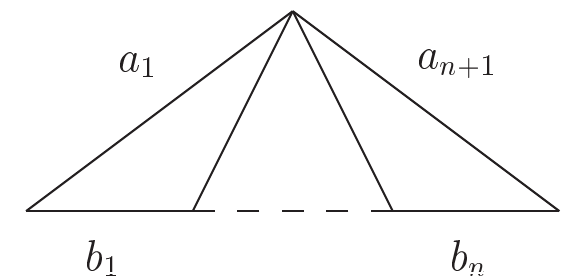}}
Taking into account that $D^{(1,d-4-x,1,1)}_{(2,1,1)}=D^{(d-4-x,1,1,1)}_{(2,d-3+x,1)}$, we get with $O(x)$ accuracy
\begin{align}
 D^{(d-4-x,1,1,1)}_{(2,d-3+x,1)} &= x \Big( D^{(d-3,1,1,1)}_{(1,d-3,1)} + \frac{\pi^\mu a^2(2)}{a(3-\mu)} D^{(1,1,1)}_{(d-3,1)}\Big)
 \notag\\
 &
\, +\frac{\pi^\mu (1-x)a(1,2-x)}{a(3-\mu-x)}D^{(1,\mu-1+x,1)}_{(1,1)}.
\end{align}
The last term  almost coincides with the famous $\Pi(x)$ function~\cite{Vasiliev:1982dc}
$\left(\Pi(x)=D^{(1,\mu-1+x,\mu-1)}_{(1,\mu-1)}\right) $
\begin{align}
D^{(1,\mu-1+x,1)}_{(1,1)} = \Pi(-x)+O(x^2),
\end{align}
while the first two can be obtained with the help of integration-by-parts (IBP) relations~\cite{Chetyrkin:1981qh}.

For $Z(x)$ we get
\begin{align}
Z(x)&=\frac{2\pi^\mu a^2(2)}{a(3-\mu)}\left\{\left(1-\frac x 2 B_3\right)\Pi(0) -D^{(1,1,1)}_{(d-3,1)}\right\}
\notag\\
&\quad
 + 2Y(x) +O(x^2),
\end{align}
where
\begin{align*}
Y(x)&=D^{(d-3-x,1,1,1)}_{(1,1,d-3+x)} =D^{(d-3-x,1,1,1)}_{(1,d-3+x,1)}
\\
&=
\frac1x \pi^\mu a(2)\Biggl(
\frac{ a(1-x)}{(2-\mu-x)a(3-\mu-x)}
\\
&\quad \left( x\Pi(-x) + (\mu-2) D^{(1,1,1)}_{(d-3-x,1)}\right)
+\frac{a(1)J(x)}{a(3-\mu)}
\Biggr)
\end{align*}
and
\begin{align}
J(x) = D^{(d-3-x,1,1)}_{(1,d-3+x)} =J(-x).
\end{align}
We use the representation for the function $\Pi(x)$ derived in \cite[Eq.~(3)]{Broadhurst:1996yc}
 \begin{align}
\Pi(x) &=-\frac{3\pi^{d}a(1)}{a(2-\mu)} \Biggl\{ C(1)\biggl(1
 +x
 \big[\psi(1)-\psi(2-\mu) \big] \biggr)
 \notag\\
 &\quad
 +x\left(\Xi(\mu)-\frac13 D(1)
 -\frac{\zeta_3}{12}\right)
 \Biggr\} +O(x^2)
 \notag\\
 &
 =\frac{\pi^{d}a(1)}{a(2-\mu)} \left(\widebar \Pi_0 +x\widebar \Pi_1 +\ldots\right).
 \end{align}
 where the functions $C$ and $D$ are defined in Eq.~\eqref{eq:BCD}, and
 \begin{align}
 \Xi(\mu) &=4\int_0^1 \frac{dx x^{2\mu-3}}{1-x^2}\left(\Li_2(-x)-\Li_2(-1)\right)
 \notag\\
 &
 =2\sum_{n=1}^\infty\frac{(-1)^n}{n^2}\left(\psi(\mu-1)-\psi\left(\mu-1+\frac n2\right)\right).
 \end{align}
Using a representation obtained in \cite[Eq.~(3.62)]{Kotikov:2018wxe}, we get for the function $J(x)$
\begin{align*}
J(x)&=\frac{\pi^d a(2)}{a(2-\mu)}\Biggl\{
B_3+\frac1{\mu-2} -\frac{4}{\eta_1}\frac{(\mu-2)(2\mu-3)}{(\mu-1)\mu}
\notag\\
&\quad +x^2\Biggl(
-\frac{4}{\eta_1}\frac{(\mu-2)(2\mu-3)}{(\mu-1)\, \mu} \left(C_3+\frac{1}{(\mu-2)^2}\right)
\notag\\
&\quad
+\frac12\psi^{\prime\prime}(2\mu-3) 
+2\zeta_3 + \Phi(\mu)  +\frac{\pi^2}{\sin^2\pi\mu}\Omega(\mu)
\notag\\
&\quad
-\Big(\psi^\prime(2\mu-3) + \psi^\prime(\mu-1)\Big) \Big( \psi(2\mu-3) - \psi(1)\Big)
\notag\\
&\quad
+\psi^\prime(2-\mu) \Big( \psi(2-\mu) - \psi(\mu-1)\Big)
\Biggr)
\Biggr\}
+O(x^4) \nonumber\\
&= \dfrac{\pi^d a(2)}{a(2- \mu)}\biggl\{\widebar{J}_0 + x^2\widebar{J}_1 + O(x^4)\biggr\},
\end{align*}
where
\begin{align}
\Phi(\mu)&=\sum_{n=1}^\infty\frac1{n^2} \Big(\psi(n+2\mu-3)-\psi(2\mu-3)\Big)\,,
\notag\\
\Omega(\mu) &=
\frac{\mu-2}{\mu-1}(2\mu-3)\times
{}_{4}F_3\left(\genfrac{}{}{0pt}{0}{2\mu-2,3-\mu,1,1}{\mu,2,2}\Big|1\right)
\notag\\
&=\psi(2\mu-3)-\psi(1) \notag\\
&\quad
+ \frac{\Gamma(\mu-1)}{\Gamma(2-\mu)}\sum_{n=0}^\infty
\frac{n!}{(n+\mu-1)\Gamma(n+2\mu-2)}.
\end{align}

\section{Resummation of the $d \to 3$ singularity in $\gamma_{\sigma,3}(d)$\label{app:gammaSigma-resum}}

Taking the result for $\kappa_3$ in Eq.~\eqref{kappaLargeN}, one checks  that the anomalous dimension $\gamma_\sigma=-\eta-\kappa$
diverges when $d \to 3$, see Eq.~\eqref{eq:delta-sigma-div}.
In this appendix we provide a possible resummation procedure analogous to the one discussed in Section~\ref{sect:d3lim}. We should note, however, that this procedure
is rather a conjecture and its actual validity can only be checked by calculations which are not
feasible at the moment.

Consider the operator $\mathcal{O}_a = \sigma$ with the scaling dimension $\Delta_a(d)
\equiv \Delta_{\sigma}(d) = 2 + \gamma_a(d)$ and the operator $\mathcal{O}_b =
(\bar{\varphi}\varphi)(\bar{\varphi}^2)$ with the scaling dimension $\Delta_b(d)
= 4(d/2 - 1) + \gamma_b(d)$. Their quantum numbers (e.g. charge under $U(1)$) and
canonical scaling dimensions at $d = 3$,
\begin{equation}
  \Delta_{a,0}(3) = \Delta_{b,0}(3) = 2,
\end{equation}
coincide, and therefore at $d = 3$ they can mix. Note that there are no other local
operators with the same quantum numbers that can mix at order $1/N^3$.

We expect the ``exact'' scaling dimensions to smoothly resolve these two trajectories.
Diagonalizing the effective $2\times 2$ Hamiltonian leads to the following characteristic
equation
\begin{equation}
  \Delta^2 - \big(\Delta_a + \Delta_b\big)\Delta + \Delta_a\cdot\Delta_b = 0.
\end{equation}
The resummed scaling dimension then takes the form
\begin{align}
  \label{eq:gammaSigma-res-equation}
  \Delta(d) &= d - 1 + \omega_1 \nonumber \\ &\quad + \sqrt{(d - 3)^2 + \omega_1^2 +
  (2d - 2)\omega_1 - 8\omega_2},
\end{align}
where
\begin{align}
  \omega_1(d) &= \dfrac{\gamma_a + \gamma_b}{2}, \nonumber\\
  \omega_2(d) &= \dfrac{1}{4}\left(\gamma_b + \gamma_a\left(d - 2 + \dfrac{1}{2}\gamma_b
  \right)\right),
\end{align}
and the square root is understood as an analytic function on a two-sheeted Riemann surface.

The formula~\eqref{eq:gammaSigma-res-equation} allows one to resum the singular
contribution~\eqref{eq:delta-sigma-div} if both functions $\omega_1(d)$ and $\omega_2(d)$
are regular at $d = 3$. In what follows, let us demonstrate that the regularity of
$\omega_1$ necessarily fixes the regularity of $\omega_2$. Indeed, the regularity of
$\omega_1$ at order $1/N^3$ gives
\begin{equation}
  \label{eq:gamma2-prediction}
  \gamma_b(d) = -\dfrac{2048}{\pi^6N^3}\dfrac{1}{d - 3} + O(1, N^{-4}).
\end{equation}
Substituting this into the perturbative expansion for $\omega_2$, we obtain for the singular contributions at order $O(1/N^3)$
\begin{align}
 \omega_2^{(3)}(d) &= \dfrac{1}{8}\left(2(d - 2)\gamma_{a,3}(d) + 2\gamma_{b,3}(d)
 \right) + O(1) \nonumber \\
  &= \dfrac{d - 3}{4}\gamma_{a,3}(d) + O(1),
\end{align}
which is regular by virtue of Eq.~\eqref{eq:delta-sigma-div}.

Thus, this resummation procedure gives a prediction, Eq.~\eqref{eq:gamma2-prediction},  for the singularity arising in the scaling
dimension, $\Delta_b(d)$, of the operator $(\bar{\varphi}\varphi)\bar{\varphi}^2$ at $O(1/N^3)$. At the same time it shows that the result
for $\Delta_{\sigma}$ at $O(1/N^2)$ must be corrected in comparison to the naive perturbative result~\eqref{kappaLargeN}. It would be
interesting to check this proposed resummation by the actual $O(1/N^3)$ calculation for the operator
$(\bar{\varphi}\varphi)\bar{\varphi}^2$.


\section{Renormalization group functions for six dimensional theory\label{app:rged6}}

We devote this Appendix to recording the explicit expressions of the four-loop renormalization group functions for the six-dimensional
Lagrangian (\ref{lagd6}). As was evident from the large $N$ exponents derived from these at the Wilson-Fisher fixed point they played a
crucial role in verifying the correctness of the direct $1/N$ evaluation of the same exponents to $O(1/N^2)$ and $O(1/N^3)$. As a summary
of the Green functions we renormalized to achieve this we list them in Table \ref{tabd6loop} together with the number of graphs evaluated
at each loop order. In practical terms we used {\sc Qgraf} \cite{Nogueira:1991ex} to generate their electronic representation before
passing them to the integration package {\sc Forcer} \cite{Ruijl:2017cxj} written in {\sc Form}, \cite{Vermaseren:2000nd,Davies:2026cci}.

{\begin{table}[hb]
\begin{center}
\begin{tabular}{|c||c|c|c|c|c|}
\hline
Loop & $~1~$ & $~2~$ & $~3~$ & $~4~$ & Total \\
\hline
\rule{0pt}{10pt}
$\varphi \bar{\varphi}$ & $1$ & $3$ & $15$ & $109$ & $128$ \\
$\sigma \bar{\sigma}$ & $2$ & $3$ & $20$ & $124$ & $149$ \\
$\sigma \bar{\varphi} \varphi$ & $0$ & $2$ & $26$ & $313$ & $341$ \\
$\sigma^3$ & $0$ & $4$ & $26$ & $340$ & $370$ \\
${\cal O}_1$ & $0$ & $2$ & $26$ & $313$ & $341$ \\
${\cal O}_2$ & $0$ & $4$ & $26$ & $340$ & $370$ \\
${\cal O}_3$ & $2$ & $13$ & $106$ & $1051$ & $1172$ \\
${\cal O}_4$ & $2$ & $13$ & $112$ & $1106$ & $1233$ \\
${\cal O}_{(2)}$ & $0$ & $1$ & $12$ & $141$ & $144$ \\
\hline
Total & $7$ & $45$ & $369$ & $3847$ & $4268$ \\
\hline
\end{tabular}
\caption{Number of graphs contributing to the various Green functions at each loop.} \label{tabd6loop}
\end{center}
\end{table}}

We note that the distribution of graph numbers for the two vertices are respectively equivalent to those of ${\cal O}_1$ and ${\cal O}_2$.
The reason for this is that the insertion of these two operators in the respective Green functions produces an identical twin set of graphs
to those of the respective vertex functions. This does not necessarily mean that the renormalization or divergences of the vertex functions
are equivalent to those of the parallel Green functions with an operator insertion. There is mixing in the case of the latter for instance.

First, the anomalous dimensions of the two fields are
\begin{widetext}

\begin{eqnarray}
\hat{\gamma}_\varphi(g_1,g_2) &=&
-~ \frac{1}{6} g_1^2
- \left[
\frac{11}{216} g_1^4
+ \frac{11}{432} g_1^2 g_2^2
+ \frac{11}{432} N g_1^4
\right]
\nonumber \\
&&
+ \left[
\frac{1}{6} \zeta_3 g_1^4 g_2^2
+ \frac{1}{6} \zeta_3 g_1^6
+ \frac{13}{31104} N^2 g_1^6
- \frac{4765}{15552} g_1^4 g_2^2
- \frac{2461}{7776} g_1^6
- \frac{641}{15552} N g_1^6
- \frac{193}{15552} N g_1^4 g_2^2
- \frac{133}{10368} g_1^2 g_2^4
\right]
\nonumber \\
&&
+ \left[
\frac{1}{288} \zeta_4 g_1^2 g_2^6
+ \frac{1}{5184} \zeta_3 N^2 g_1^6 g_2^2
+ \frac{1}{5184} \zeta_3 N^3 g_1^8
+ \frac{1}{2239488} N^3 g_1^8
+ \frac{31}{144} \zeta_3 g_1^4 g_2^4
+ \frac{53}{108} \zeta_3 g_1^8
+ \frac{77}{5184} \zeta_3 g_1^2 g_2^6
\right. \nonumber \\
&& \left. ~~~~
+ \frac{155}{864} \zeta_3 N g_1^6 g_2^2
+ \frac{263}{1296} \zeta_3 N g_1^8
+ \frac{449}{648} \zeta_3 g_1^6 g_2^2
+ \frac{139187}{419904} g_1^4 g_2^4
+ \frac{249265}{839808} N g_1^8
+ \frac{457457}{839808} g_1^8
\right. \nonumber \\
&& \left. ~~~~
+ \frac{2635525}{1679616} g_1^6 g_2^2
- \frac{65701}{1679616} g_1^2 g_2^6
- \frac{64289}{6718464} N g_1^4 g_2^4
- \frac{11389}{34992} N g_1^6 g_2^2
- \frac{3365}{419904} N^2 g_1^8
- \frac{1937}{3359232} N^2 g_1^6 g_2^2
\right. \nonumber \\
&& \left. ~~~~
- \frac{20}{9} \zeta_5 g_1^6 g_2^2
- \frac{10}{9} \zeta_5 g_1^8
- \frac{7}{144} \zeta_4 g_1^6 g_2^2
- \frac{5}{9} \zeta_5 g_1^4 g_2^4
- \frac{5}{9} \zeta_5 N g_1^8
- \frac{5}{144} \zeta_4 g_1^4 g_2^4
- \frac{5}{288} \zeta_4 N g_1^6 g_2^2
- \frac{1}{18} \zeta_4 g_1^8
\right. \nonumber \\
&& \left. ~~~~
- \frac{1}{72} \zeta_4 N g_1^8
- \frac{1}{5184} \zeta_3 N g_1^4 g_2^4
\right] ~+~ O(g_i^{10}) \nonumber \\
\hat{\gamma}_\sigma(g_1,g_2) &=&
- \left[
\frac{1}{12} g_2^2
+ \frac{1}{12} N g_1^2
\right]
- \left[
\frac{11}{216} N g_1^4
+ \frac{11}{432} g_2^4
+ \frac{11}{432} N g_1^2 g_2^2
\right]
\nonumber \\
&&
+ \left[
\frac{1}{12} \zeta_3 N g_1^6
+ \frac{1}{24} \zeta_3 g_2^6
+ \frac{1}{20736} N^2 g_1^4 g_2^2
+ \frac{5}{24} \zeta_3 N g_1^4 g_2^2
- \frac{5357}{62208} g_2^6
- \frac{2677}{15552} N g_1^6
- \frac{409}{31104} N g_1^2 g_2^4
\right. \nonumber \\
&& \left. ~~~~
- \frac{131}{324} N g_1^4 g_2^2
- \frac{103}{7776} N^2 g_1^6
\right]
\nonumber \\
&&
+ \left[
\frac{1}{1296} \zeta_3 N^2 g_1^4 g_2^4
+ \frac{1}{2592} \zeta_3 N^3 g_1^6 g_2^2
+ \frac{11}{144} \zeta_3 N^2 g_1^8
+ \frac{65}{162} \zeta_3 N g_1^4 g_2^4
+ \frac{67}{648} \zeta_3 N^2 g_1^6 g_2^2
+ \frac{97}{864} \zeta_3 g_2^8
\right. \nonumber \\
&& \left. ~~~~
+ \frac{109}{2592} \zeta_3 N g_1^2 g_2^6
+ \frac{151}{1024} g_2^8
+ \frac{193}{648} \zeta_3 N g_1^8
+ \frac{247}{324} \zeta_3 N g_1^6 g_2^2
+ \frac{20255}{104976} N g_1^8
+ \frac{76021}{419904} N^2 g_1^8
\right. \nonumber \\
&& \left. ~~~~
+ \frac{2182771}{3359232} N g_1^4 g_2^4
+ \frac{2350957}{1679616} N g_1^6 g_2^2
- \frac{245561}{1679616} N^2 g_1^6 g_2^2
- \frac{5969}{93312} N g_1^2 g_2^6
- \frac{1939}{2239488} N^2 g_1^4 g_2^4
\right. \nonumber \\
&& \left. ~~~~
- \frac{1589}{3359232} N^3 g_1^8
- \frac{59}{1119744} N^3 g_1^6 g_2^2
- \frac{20}{9} \zeta_5 N g_1^6 g_2^2
- \frac{10}{9} \zeta_5 N g_1^4 g_2^4
- \frac{5}{9} \zeta_5 N g_1^8
- \frac{5}{18} \zeta_5 g_2^8
- \frac{5}{18} \zeta_5 N^2 g_1^8
\right. \nonumber \\
&& \left. ~~~~
- \frac{5}{144} \zeta_4 N^2 g_1^6 g_2^2
- \frac{5}{288} \zeta_4 N g_1^4 g_2^4
- \frac{1}{18} \zeta_4 N g_1^6 g_2^2
- \frac{1}{36} \zeta_4 N g_1^8
- \frac{1}{72} \zeta_4 N g_1^2 g_2^6
- \frac{1}{96} \zeta_4 g_2^8
- \frac{1}{144} \zeta_4 N^2 g_1^8
\right. \nonumber \\
&& \left. ~~~~
- \frac{1}{2592} \zeta_3 N^3 g_1^8
\right] ~+~ O(g_i^{10}) ~.
\end{eqnarray}
where the order symbol indicates all combinations of the renormalized coupling
to the given power. The renormalization of the entities of the Lagrangian is
completed with the two $\beta$-functions which are
\begin{eqnarray}
\hat{\beta}_1(g_1,g_2) &=&
- \left[
\frac{1}{6} g_1^3
+ \frac{1}{24} g_1 g_2^2
+ \frac{1}{24} N g_1^3
\right]
- \left[
\frac{227}{432} g_1^3 g_2^2
+ \frac{119}{216} g_1^5
+ \frac{11}{216} N g_1^5
+ \frac{11}{864} g_1 g_2^4
+ \frac{11}{864} N g_1^3 g_2^2
\right]
\nonumber \\
&&
+ \left[
\frac{1}{6} \zeta_3 g_1^5 g_2^2
+ \frac{1}{6} \zeta_3 g_1^7
+ \frac{1}{24} \zeta_3 N g_1^7
+ \frac{1}{48} \zeta_3 g_1 g_2^6
+ \frac{1}{41472} N^2 g_1^5 g_2^2
+ \frac{5}{48} \zeta_3 N g_1^5 g_2^2
+ \frac{2939}{7776} g_1^7
+ \frac{3467}{10368} g_1^3 g_2^4
\right. \nonumber \\
&& \left. ~~~~
+ \frac{9217}{31104} N g_1^7
+ \frac{22775}{15552} g_1^5 g_2^2
- \frac{5713}{15552} N g_1^5 g_2^2
- \frac{5357}{124416} g_1 g_2^6
- \frac{409}{62208} N g_1^3 g_2^4
- \frac{193}{31104} N^2 g_1^7
\right]
\nonumber \\
&&
+ \left[
\frac{1}{288} \zeta_4 g_1^3 g_2^6
+ \frac{1}{2592} \zeta_3 N^2 g_1^5 g_2^4
+ \frac{1}{5184} \zeta_3 N^3 g_1^7 g_2^2
+ \frac{11}{288} \zeta_3 N^2 g_1^9
+ \frac{97}{1728} \zeta_3 g_1 g_2^8
+ \frac{109}{5184} \zeta_3 N g_1^3 g_2^6
\right. \nonumber \\
&& \left. ~~~~
+ \frac{151}{2048} g_1 g_2^8
+ \frac{269}{5184} \zeta_3 N^2 g_1^7 g_2^2
+ \frac{751}{5184} \zeta_3 N g_1^5 g_2^4
+ \frac{2245}{2592} \zeta_3 N g_1^7 g_2^2
+ \frac{4447}{23328} N^2 g_1^9
+ \frac{349195}{839808} g_1^5 g_2^4
\right. \nonumber \\
&& \left. ~~~~
+ \frac{465415}{279936} N g_1^9
+ \frac{937117}{1679616} g_1^7 g_2^2
+ \frac{1766857}{3359232} N g_1^5 g_2^4
- \frac{2534267}{3359232} N g_1^7 g_2^2
- \frac{829471}{839808} g_1^9
- \frac{443593}{1679616} g_1^3 g_2^6
\right. \nonumber \\
&& \left. ~~~~
- \frac{91889}{1679616} N^2 g_1^7 g_2^2
- \frac{5969}{186624} N g_1^3 g_2^6
- \frac{2539}{648} \zeta_3 g_1^7 g_2^2
- \frac{1939}{4478976} N^2 g_1^5 g_2^4
- \frac{1507}{5184} \zeta_3 g_1^3 g_2^6
- \frac{793}{3359232} N^3 g_1^9
\right. \nonumber \\
&& \left. ~~~~
- \frac{305}{144} \zeta_3 g_1^5 g_2^4
- \frac{59}{2239488} N^3 g_1^7 g_2^2
- \frac{58}{27} \zeta_3 N g_1^9
- \frac{20}{9} \zeta_5 g_1^7 g_2^2
- \frac{13}{288} \zeta_4 N g_1^7 g_2^2
- \frac{10}{9} \zeta_5 g_1^9
- \frac{10}{9} \zeta_5 N g_1^7 g_2^2
\right. \nonumber \\
&& \left. ~~~~
- \frac{7}{144} \zeta_4 g_1^7 g_2^2
- \frac{5}{6} \zeta_5 N g_1^9
- \frac{5}{9} \zeta_5 g_1^5 g_2^4
- \frac{5}{9} \zeta_5 N g_1^5 g_2^4
- \frac{5}{36} \zeta_5 g_1 g_2^8
- \frac{5}{36} \zeta_5 N^2 g_1^9
- \frac{5}{144} \zeta_4 g_1^5 g_2^4
\right. \nonumber \\
&& \left. ~~~~
- \frac{5}{288} \zeta_4 N^2 g_1^7 g_2^2
- \frac{5}{576} \zeta_4 N g_1^5 g_2^4
- \frac{1}{18} \zeta_4 g_1^9
- \frac{1}{36} \zeta_4 N g_1^9
- \frac{1}{108} \zeta_3 g_1^9
- \frac{1}{144} \zeta_4 N g_1^3 g_2^6
- \frac{1}{192} \zeta_4 g_1 g_2^8
\right. \nonumber \\
&& \left. ~~~~
- \frac{1}{288} \zeta_4 N^2 g_1^9
\right] ~+~ O(g_i^{11}) \nonumber \\
\hat{\beta}_2(g_1,g_2) &=&
- \left[
\frac{1}{8} g_2^3
+ \frac{1}{8} N g_1^2 g_2
\right]
- \left[
\frac{119}{144} N g_1^4 g_2
+ \frac{83}{288} g_2^5
+ \frac{11}{288} N g_1^2 g_2^3
\right]
\nonumber \\
&&
+ \left[
\frac{1}{8} \zeta_3 N g_1^6 g_2
+ \frac{1}{16} \zeta_3 g_2^7
+ \frac{1}{13824} N^2 g_1^4 g_2^3
+ \frac{5}{16} \zeta_3 N g_1^4 g_2^3
+ \frac{673}{864} N g_1^4 g_2^3
+ \frac{10627}{41472} g_2^7
+ \frac{13307}{10368} N g_1^6 g_2
\right. \nonumber \\
&& \left. ~~~~
- \frac{2785}{20736} N g_1^2 g_2^5
- \frac{697}{5184} N^2 g_1^6 g_2
\right]
\nonumber \\
&&
+ \left[
\frac{1}{864} \zeta_3 N^2 g_1^4 g_2^5
+ \frac{1}{1728} \zeta_3 N^3 g_1^6 g_2^3
+ \frac{31}{2239488} N^3 g_1^8 g_2
+ \frac{109}{1728} \zeta_3 N g_1^2 g_2^7
+ \frac{139}{432} \zeta_3 N^2 g_1^6 g_2^3
+ \frac{4607}{55296} g_2^9
\right. \nonumber \\
&& \left. ~~~~
+ \frac{10831}{62208} N g_1^2 g_2^7
+ \frac{31685}{1492992} N^2 g_1^4 g_2^5
+ \frac{85783}{1119744} N^2 g_1^6 g_2^3
+ \frac{2439301}{1119744} N g_1^6 g_2^3
- \frac{1047185}{2239488} N g_1^4 g_2^5
\right. \nonumber \\
&& \left. ~~~~
- \frac{43211}{279936} N^2 g_1^8 g_2
- \frac{40495}{69984} N g_1^8 g_2
- \frac{959}{432} \zeta_3 N g_1^8 g_2
- \frac{833}{216} \zeta_3 N g_1^6 g_2^3
- \frac{263}{576} \zeta_3 g_2^9
- \frac{79}{108} \zeta_3 N g_1^4 g_2^5
\right. \nonumber \\
&& \left. ~~~~
- \frac{59}{746496} N^3 g_1^6 g_2^3
- \frac{41}{96} \zeta_3 N^2 g_1^8 g_2
- \frac{10}{3} \zeta_5 N g_1^6 g_2^3
- \frac{5}{3} \zeta_5 N g_1^4 g_2^5
- \frac{5}{6} \zeta_5 N g_1^8 g_2
- \frac{5}{12} \zeta_5 g_2^9
- \frac{5}{12} \zeta_5 N^2 g_1^8 g_2
\right. \nonumber \\
&& \left. ~~~~
- \frac{5}{96} \zeta_4 N^2 g_1^6 g_2^3
- \frac{5}{192} \zeta_4 N g_1^4 g_2^5
- \frac{1}{12} \zeta_4 N g_1^6 g_2^3
- \frac{1}{24} \zeta_4 N g_1^8 g_2
- \frac{1}{48} \zeta_4 N g_1^2 g_2^7
- \frac{1}{64} \zeta_4 g_2^9
\right. \nonumber \\
&& \left. ~~~~
- \frac{1}{96} \zeta_4 N^2 g_1^8 g_2
- \frac{1}{1728} \zeta_3 N^3 g_1^8 g_2
\right] ~+~ O(g_i^{11}) ~.
\label{betad6}
\end{eqnarray}
For the renormalization of the four operators comprising the set that leads to
the $4$~$\times$~$4$ anomalous dimension  mixing matrix, each operator in turn
is inserted at zero momentum into a Green function whose external legs are
equivalent to those of the operator itself. In nullifying the momentum flowing
through the operator the Green function becomes in effect a $2$-point
function meaning that the {\sc Forcer} algorithm can be readily applied. We
find
\begin{eqnarray}
\hat{\gamma}_{11}(g_1,g_2) &=&
- \frac{1}{6} g_1^2
- \left[
\frac{119}{216} g_1^4
+ \frac{11}{432} g_1^2 g_2^2
+ \frac{11}{432} N g_1^4
\right]
\nonumber \\
&&
+ \left[
\frac{1}{6} \zeta_3 g_1^4 g_2^2
+ \frac{1}{6} \zeta_3 g_1^6
+ \frac{13}{31104} N^2 g_1^6
+ \frac{1823}{15552} g_1^4 g_2^2
+ \frac{2939}{7776} g_1^6
+ \frac{5947}{15552} N g_1^6
- \frac{193}{15552} N g_1^4 g_2^2
- \frac{133}{10368} g_1^2 g_2^4
\right]
\nonumber \\
&&
+ \left[
\frac{1}{288} \zeta_4 g_1^2 g_2^6
+ \frac{1}{5184} \zeta_3 N^2 g_1^6 g_2^2
+ \frac{1}{5184} \zeta_3 N^3 g_1^8
+ \frac{1}{2239488} N^3 g_1^8
+ \frac{77}{5184} \zeta_3 g_1^2 g_2^6
+ \frac{84071}{839808} N^2 g_1^8
\right. \nonumber \\
&& \left. ~~~~
+ \frac{219997}{1679616} g_1^6 g_2^2
+ \frac{596245}{839808} g_1^4 g_2^4
+ \frac{1315225}{839808} N g_1^8
- \frac{829471}{839808} g_1^8
- \frac{65701}{1679616} g_1^2 g_2^6
- \frac{64289}{6718464} N g_1^4 g_2^4
\right. \nonumber \\
&& \left. ~~~~
- \frac{7483}{34992} N g_1^6 g_2^2
- \frac{2977}{1296} \zeta_3 N g_1^8
- \frac{1937}{3359232} N^2 g_1^6 g_2^2
- \frac{373}{864} \zeta_3 N g_1^6 g_2^2
- \frac{55}{648} \zeta_3 g_1^6 g_2^2
- \frac{20}{9} \zeta_5 g_1^6 g_2^2
\right. \nonumber \\
&& \left. ~~~~
- \frac{19}{48} \zeta_3 g_1^4 g_2^4
- \frac{10}{9} \zeta_5 g_1^8
- \frac{7}{144} \zeta_4 g_1^6 g_2^2
- \frac{5}{9} \zeta_5 g_1^4 g_2^4
- \frac{5}{9} \zeta_5 N g_1^8
- \frac{5}{144} \zeta_4 g_1^4 g_2^4
- \frac{5}{288} \zeta_4 N g_1^6 g_2^2
- \frac{1}{18} \zeta_4 g_1^8
\right. \nonumber \\
&& \left. ~~~~
- \frac{1}{72} \zeta_4 N g_1^8
- \frac{1}{108} \zeta_3 g_1^8
- \frac{1}{5184} \zeta_3 N g_1^4 g_2^4
\right] ~+~ O(g_i^{10}) \nonumber \\
\hat{\gamma}_{12}(g_1,g_2) &=&
- \frac{1}{2} N g_1^3 g_2
+ \left[
\frac{43}{36} N g_1^5 g_2
+ \frac{61}{144} N g_1^3 g_2^3
- \frac{11}{144} N^2 g_1^5 g_2
\right]
\nonumber \\
&&
+ \left[
\frac{1}{18} \zeta_3 N^2 g_1^5 g_2^3
+ \frac{5}{10368} N^3 g_1^7 g_2
+ \frac{17}{243} N^2 g_1^5 g_2^3
- \frac{4319}{31104} N g_1^3 g_2^5
- \frac{2813}{7776} N g_1^5 g_2^3
\right. \nonumber \\
&& \left. ~~~~
- \frac{307}{648} N^2 g_1^7 g_2
- \frac{43}{216} N g_1^7 g_2
- \frac{16}{9} \zeta_3 N g_1^5 g_2^3
- \frac{8}{3} \zeta_3 N g_1^7 g_2
- \frac{4}{9} \zeta_3 N g_1^3 g_2^5
- \frac{1}{6} \zeta_3 N^2 g_1^7 g_2
\right] ~+~ O(g_i^{10}) \nonumber \\
\hat{\gamma}_{21}(g_1,g_2) &=&
- \frac{1}{2} g_1^3 g_2
+ \left[
\frac{25}{72} g_1^3 g_2^3
+ \frac{97}{72} g_1^5 g_2
- \frac{11}{72} N g_1^5 g_2
\right]
\nonumber \\
&&
+ \left[
\frac{11}{12} \zeta_3 N g_1^7 g_2
+ \frac{91}{432} N g_1^5 g_2^3
+ \frac{295}{15552} N^2 g_1^7 g_2
+ \frac{415}{972} g_1^7 g_2
- \frac{19291}{15552} N g_1^7 g_2
- \frac{3499}{15552} g_1^3 g_2^5
\right. \nonumber \\
&& \left. ~~~~
- \frac{1525}{5184} g_1^5 g_2^3
- \frac{31}{18} \zeta_3 g_1^5 g_2^3
- \frac{23}{6} \zeta_3 g_1^7 g_2
- \frac{11}{36} \zeta_3 g_1^3 g_2^5
- \frac{1}{18} \zeta_3 N g_1^5 g_2^3
\right] ~+~ O(g_i^{10}) \nonumber \\
\hat{\gamma}_{22}(g_1,g_2) &=&
- \left[
\frac{1}{12} g_2^2
+ \frac{1}{12} N g_1^2
\right]
- \left[
\frac{119}{432} g_2^4
+ \frac{65}{216} N g_1^4
+ \frac{11}{432} N g_1^2 g_2^2
\right]
\nonumber \\
&&
+ \left[
\frac{1}{12} \zeta_3 N g_1^6
+ \frac{1}{24} \zeta_3 g_2^6
+ \frac{1}{20736} N^2 g_1^4 g_2^2
+ \frac{5}{24} \zeta_3 N g_1^4 g_2^2
+ \frac{1445}{2592} N g_1^4 g_2^2
+ \frac{2723}{15552} N g_1^6
+ \frac{18619}{62208} g_2^6
\right. \nonumber \\
&& \left. ~~~~
- \frac{3973}{31104} N g_1^2 g_2^4
- \frac{25}{486} N^2 g_1^6
\right]
\nonumber \\
&&
+ \left[
\frac{1}{1296} \zeta_3 N^2 g_1^4 g_2^4
+ \frac{1}{2592} \zeta_3 N^3 g_1^6 g_2^2
+ \frac{109}{2592} \zeta_3 N g_1^2 g_2^6
+ \frac{139}{648} \zeta_3 N^2 g_1^6 g_2^2
+ \frac{193}{648} \zeta_3 N g_1^8
+ \frac{265}{27648} g_2^8
\right. \nonumber \\
&& \left. ~~~~
+ \frac{19231}{93312} N g_1^2 g_2^6
+ \frac{48497}{2239488} N^2 g_1^4 g_2^4
+ \frac{96109}{419904} N^2 g_1^8
+ \frac{133951}{1679616} N^2 g_1^6 g_2^2
+ \frac{3091081}{1679616} N g_1^6 g_2^2
\right. \nonumber \\
&& \left. ~~~~
- \frac{2195711}{3359232} N g_1^4 g_2^4
- \frac{12493}{26244} N g_1^8
- \frac{797}{324} \zeta_3 N g_1^6 g_2^2
- \frac{779}{3359232} N^3 g_1^8
- \frac{443}{864} \zeta_3 g_2^8
- \frac{79}{162} \zeta_3 N g_1^4 g_2^4
\right. \nonumber \\
&& \left. ~~~~
- \frac{59}{1119744} N^3 g_1^6 g_2^2
- \frac{43}{144} \zeta_3 N^2 g_1^8
- \frac{20}{9} \zeta_5 N g_1^6 g_2^2
- \frac{10}{9} \zeta_5 N g_1^4 g_2^4
- \frac{5}{9} \zeta_5 N g_1^8
- \frac{5}{18} \zeta_5 g_2^8
- \frac{5}{18} \zeta_5 N^2 g_1^8
\right. \nonumber \\
&& \left. ~~~~
- \frac{5}{144} \zeta_4 N^2 g_1^6 g_2^2
- \frac{5}{288} \zeta_4 N g_1^4 g_2^4
- \frac{1}{18} \zeta_4 N g_1^6 g_2^2
- \frac{1}{36} \zeta_4 N g_1^8
- \frac{1}{72} \zeta_4 N g_1^2 g_2^6
- \frac{1}{96} \zeta_4 g_2^8
- \frac{1}{144} \zeta_4 N^2 g_1^8
\right. \nonumber \\
&& \left. ~~~~
- \frac{1}{2592} \zeta_3 N^3 g_1^8
\right] ~+~ O(g_i^{10})
\end{eqnarray}
for the first partition and
\begin{eqnarray}
\hat{\gamma}_{33}(g_1,g_2) &=&
\frac{1}{3} g_1^2
+ \left[
\frac{1}{54} g_1^4
+ \frac{5}{216} g_1^2 g_2^2
- \frac{11}{108} N g_1^4
\right]
\nonumber \\
&&
+ \left[
\frac{2}{3} \zeta_3 g_1^6
+ \frac{23}{1728} g_1^2 g_2^4
+ \frac{761}{972} g_1^4 g_2^2
+ \frac{803}{15552} N^2 g_1^6
+ \frac{1963}{7776} N g_1^4 g_2^2
+ \frac{2009}{7776} N g_1^6
+ \frac{2263}{3888} g_1^6
- \frac{1}{3} \zeta_3 g_1^4 g_2^2
\right]
\nonumber \\
&&
+ \left[
\frac{1}{18} \zeta_3 N^2 g_1^8
+ \frac{5}{72} \zeta_4 g_1^4 g_2^4
+ \frac{5}{144} \zeta_4 N g_1^6 g_2^2
+ \frac{13}{1296} \zeta_3 N^3 g_1^8
+ \frac{17}{324} \zeta_3 N g_1^4 g_2^4
+ \frac{20}{9} \zeta_5 g_1^8
+ \frac{40}{9} \zeta_5 g_1^4 g_2^4
\right. \nonumber \\
&& \left. ~~~~
+ \frac{40}{9} \zeta_5 g_1^6 g_2^2
+ \frac{40}{9} \zeta_5 N g_1^8
+ \frac{161}{2592} \zeta_3 N^2 g_1^6 g_2^2
+ \frac{33571}{839808} g_1^2 g_2^6
+ \frac{99877}{93312} N g_1^6 g_2^2
- \frac{4737607}{839808} g_1^6 g_2^2
\right. \nonumber \\
&& \left. ~~~~
- \frac{1162823}{839808} g_1^4 g_2^4
- \frac{281927}{1679616} N g_1^4 g_2^4
- \frac{236249}{104976} g_1^8
- \frac{90431}{52488} N g_1^8
- \frac{63587}{419904} N^2 g_1^8
- \frac{31177}{1679616} N^2 g_1^6 g_2^2
\right. \nonumber \\
&& \left. ~~~~
- \frac{1985}{648} \zeta_3 N g_1^8
- \frac{1387}{279936} N^3 g_1^8
- \frac{599}{216} \zeta_3 g_1^4 g_2^4
- \frac{511}{648} \zeta_3 g_1^6 g_2^2
- \frac{71}{144} \zeta_3 N g_1^6 g_2^2
- \frac{41}{2592} \zeta_3 g_1^2 g_2^6
- \frac{26}{27} \zeta_3 g_1^8
\right. \nonumber \\
&& \left. ~~~~
- \frac{7}{18} \zeta_4 g_1^8
- \frac{7}{72} \zeta_4 N g_1^8
- \frac{1}{36} \zeta_4 g_1^6 g_2^2
- \frac{1}{144} \zeta_4 g_1^2 g_2^6
\right] ~+~ O(g_i^{10}) \nonumber \\
\hat{\gamma}_{34}(g_1,g_2) &=&
\frac{1}{2} N g_1^2
+ \left[
\frac{1}{6} N g_1^4
- \frac{1}{8} N g_1^2 g_2^2
\right]
\nonumber \\
&&
+ \left[
\frac{1}{2} \zeta_3 N g_1^4 g_2^2
+ \frac{1}{4} N^2 g_1^6
+ \frac{13}{18} N g_1^4 g_2^2
+ \frac{47}{576} N^2 g_1^4 g_2^2
+ \frac{155}{576} N g_1^2 g_2^4
+ \frac{1129}{864} N g_1^6
- \frac{1}{2} \zeta_3 N g_1^6
\right]
\nonumber \\
&&
+ \left[
\frac{1}{6} \zeta_4 N^2 g_1^8
+ \frac{1}{12} \zeta_4 N g_1^6 g_2^2
+ \frac{1}{12} \zeta_3 N^2 g_1^4 g_2^4
+ \frac{1}{24} \zeta_3 N^3 g_1^8
+ \frac{1}{48} \zeta_3 N^3 g_1^6 g_2^2
+ \frac{20}{3} \zeta_5 N g_1^8
+ \frac{40}{3} \zeta_5 N g_1^6 g_2^2
\right. \nonumber \\
&& \left. ~~~~
+ \frac{55}{54} \zeta_3 N^2 g_1^8
+ \frac{145}{216} \zeta_3 N g_1^4 g_2^4
+ \frac{995}{10368} N g_1^2 g_2^6
+ \frac{50639}{46656} N^2 g_1^6 g_2^2
- \frac{814007}{93312} N g_1^6 g_2^2
- \frac{42787}{23328} N^2 g_1^8
\right. \nonumber \\
&& \left. ~~~~
- \frac{21035}{11664} N g_1^8
- \frac{1175}{864} N g_1^4 g_2^4
- \frac{797}{108} \zeta_3 N g_1^6 g_2^2
- \frac{749}{23328} N^3 g_1^8
- \frac{215}{20736} N^3 g_1^6 g_2^2
- \frac{187}{20736} N^2 g_1^4 g_2^4
\right. \nonumber \\
&& \left. ~~~~
- \frac{139}{36} \zeta_3 N g_1^8
- \frac{11}{54} \zeta_3 N^2 g_1^6 g_2^2
- \frac{5}{24} \zeta_4 N g_1^4 g_2^4
- \frac{5}{24} \zeta_4 N^2 g_1^6 g_2^2
- \frac{5}{48} \zeta_3 N g_1^2 g_2^6
- \frac{1}{12} \zeta_4 N g_1^8
\right] ~+~ O(g_i^{10}) \nonumber \\
\hat{\gamma}_{43}(g_1,g_2) &=&
\frac{1}{2} g_1^2
+ \left[
\frac{7}{72} N g_1^4
- \frac{1}{36} g_1^2 g_2^2
- \frac{1}{36} g_1^4
\right]
\nonumber \\
&&
+ \left[
\frac{1}{2} \zeta_3 g_1^4 g_2^2
+ \frac{1327}{5184} N g_1^6
+ \frac{1793}{10368} g_1^2 g_2^4
+ \frac{3455}{2592} g_1^6
+ \frac{4673}{5184} g_1^4 g_2^2
- \frac{125}{5184} N g_1^4 g_2^2
- \frac{11}{1152} N^2 g_1^6
- \frac{1}{2} \zeta_3 g_1^6
\right]
\nonumber \\
&&
\nonumber \\
&&
+ \left[
\frac{5}{12} \zeta_4 g_1^8
+ \frac{7}{216} \zeta_3 N g_1^4 g_2^4
+ \frac{19}{18} \zeta_3 N g_1^8
+ \frac{19}{20736} N^3 g_1^8
+ \frac{20}{3} \zeta_5 g_1^8
+ \frac{23}{108} \zeta_3 g_1^4 g_2^4
+ \frac{40}{3} \zeta_5 g_1^6 g_2^2
+ \frac{41}{288} \zeta_3 g_1^2 g_2^6
\right. \nonumber \\
&& \left. ~~~~
+ \frac{277}{432} \zeta_3 N g_1^6 g_2^2
+ \frac{565}{279936} g_1^2 g_2^6
+ \frac{2231}{186624} N^2 g_1^6 g_2^2
+ \frac{12047}{139968} N g_1^4 g_2^4
+ \frac{34187}{279936} N^2 g_1^8
+ \frac{89191}{279936} N g_1^6 g_2^2
\right. \nonumber \\
&& \left. ~~~~
- \frac{1946423}{279936} g_1^6 g_2^2
- \frac{221515}{69984} g_1^8
- \frac{205105}{139968} N g_1^8
- \frac{36139}{23328} g_1^4 g_2^4
- \frac{871}{108} \zeta_3 g_1^6 g_2^2
- \frac{401}{108} \zeta_3 g_1^8
- \frac{11}{24} \zeta_4 g_1^6 g_2^2
\right. \nonumber \\
&& \left. ~~~~
- \frac{7}{864} \zeta_3 N^2 g_1^6 g_2^2
- \frac{5}{48} \zeta_4 N g_1^6 g_2^2
- \frac{1}{12} \zeta_4 N g_1^8
- \frac{1}{48} \zeta_4 g_1^2 g_2^6
- \frac{1}{108} \zeta_3 N^2 g_1^8
- \frac{1}{432} \zeta_3 N^3 g_1^8
\right] ~+~ O(g_i^{10}) \nonumber \\
\hat{\gamma}_{44}(g_1,g_2) &=&
\left[
\frac{5}{12} g_2^2
- \frac{1}{12} N g_1^2
\right]
+ \left[
\frac{13}{108} N g_1^2 g_2^2
- \frac{19}{108} N g_1^4
- \frac{1}{216} g_2^4
\right]
\nonumber \\
&&
+ \left[
\frac{1}{24} \zeta_3 g_2^6
+ \frac{5}{31104} N g_1^2 g_2^4
+ \frac{7}{12} \zeta_3 N g_1^6
+ \frac{1987}{1296} N g_1^4 g_2^2
+ \frac{35539}{62208} g_2^6
- \frac{823}{7776} N^2 g_1^6
- \frac{607}{15552} N g_1^6
\right. \nonumber \\
&& \left. ~~~~
- \frac{395}{20736} N^2 g_1^4 g_2^2
- \frac{7}{24} \zeta_3 N g_1^4 g_2^2
\right]
\nonumber \\
&&
+ \left[
\frac{2}{81} \zeta_3 N^2 g_1^6 g_2^2
+ \frac{5}{72} \zeta_4 N^2 g_1^6 g_2^2
+ \frac{20}{9} \zeta_5 g_2^8
+ \frac{20}{9} \zeta_5 N^2 g_1^8
+ \frac{40}{9} \zeta_5 N g_1^6 g_2^2
+ \frac{80}{9} \zeta_5 N g_1^4 g_2^4
+ \frac{113}{1296} \zeta_3 N g_1^2 g_2^6
\right. \nonumber \\
&& \left. ~~~~
+ \frac{205}{648} N g_1^2 g_2^6
+ \frac{325}{162} \zeta_3 N g_1^8
+ \frac{1001}{139968} N^2 g_1^4 g_2^4
+ \frac{1253}{559872} N^3 g_1^6 g_2^2
+ \frac{4159}{839808} N^3 g_1^8
+ \frac{52849}{419904} N^2 g_1^6 g_2^2
\right. \nonumber \\
&& \left. ~~~~
- \frac{4007405}{839808} N g_1^4 g_2^4
- \frac{3587893}{839808} N g_1^6 g_2^2
- \frac{266207}{186624} g_2^8
- \frac{72533}{419904} N^2 g_1^8
- \frac{9467}{209952} N g_1^8
- \frac{1583}{324} \zeta_3 N g_1^4 g_2^4
\right. \nonumber \\
&& \left. ~~~~
- \frac{1141}{648} \zeta_3 N g_1^6 g_2^2
- \frac{163}{72} \zeta_3 N^2 g_1^8
- \frac{119}{108} \zeta_3 g_2^8
- \frac{20}{9} \zeta_5 N g_1^8
- \frac{7}{648} \zeta_3 N^3 g_1^8
- \frac{7}{1296} \zeta_3 N^3 g_1^6 g_2^2
- \frac{5}{18} \zeta_4 N g_1^8
\right. \nonumber \\
&& \left. ~~~~
- \frac{5}{72} \zeta_4 N g_1^4 g_2^4
- \frac{5}{72} \zeta_4 N^2 g_1^8
- \frac{1}{24} \zeta_4 g_2^8
- \frac{1}{72} \zeta_4 N g_1^2 g_2^6
- \frac{1}{72} \zeta_4 N g_1^6 g_2^2
- \frac{1}{162} \zeta_3 N^2 g_1^4 g_2^4
\right] ~+~ O(g_i^{10})
\end{eqnarray}
for the second one. Finally the anomalous dimension of the traceless symmetric
dimension-two scalar bilinear operator is
\begin{eqnarray}
\hat{\gamma}_{{\cal O}_{(2)}}(g_1,g_2) &=&
-~ \frac{1}{6} g_1^2
- \left[
\frac{11}{432} g_1^2 g_2^2
+ \frac{11}{432} N g_1^4
+ \frac{119}{216} g_1^4
\right]
\nonumber \\
&&
+ \left[
\frac{2939}{7776} g_1^6
+ \frac{1823}{15552} g_1^4 g_2^2
+ \frac{13}{31104} N^2 g_1^6
+ \frac{1}{6} \zeta_3 g_1^4 g_2^2
+ \frac{1}{6} \zeta_3 g_1^6
- \frac{133}{10368} g_1^2 g_2^4
- \! \frac{193}{15552} N g_1^4 g_2^2
- \frac{1829}{15552} N g_1^6
\right]
\nonumber \\
&&
+ \left[
\frac{596245}{839808} g_1^4 g_2^4
+ \frac{405433}{839808} N g_1^8
+ \frac{219997}{1679616} g_1^6 g_2^2
+ \frac{77}{5184} \zeta_3 g_1^2 g_2^6
+ \frac{59}{864} \zeta_3 N g_1^6 g_2^2
+ \frac{1}{288} \zeta_4 g_1^2 g_2^6
\right. \nonumber \\
&& \left. ~~~~
+ \frac{1}{5184} \zeta_3 N^2 g_1^6 g_2^2
+ \frac{1}{5184} \zeta_3 N^3 g_1^8
+ \frac{1}{2239488} N^3 g_1^8
- \frac{1}{18} \zeta_4 g_1^8
- \frac{1}{72} \zeta_4 N g_1^8
- \frac{1}{108} \zeta_3 g_1^8
- \frac{1}{5184} \zeta_3 N g_1^4 g_2^4
\right. \nonumber \\
&& \left. ~~~~
- \frac{5}{9} \zeta_5 g_1^4 g_2^4
- \frac{5}{9} \zeta_5 N g_1^8
- \frac{5}{144} \zeta_4 g_1^4 g_2^4
- \frac{5}{288} \zeta_4 N g_1^6 g_2^2
- \frac{7}{144} \zeta_4 g_1^6 g_2^2
- \frac{10}{9} \zeta_5 g_1^8
- \frac{19}{48} \zeta_3 g_1^4 g_2^4
- \frac{20}{9} \zeta_5 g_1^6 g_2^2
\right. \nonumber \\
&& \left. ~~~~
- \frac{55}{648} \zeta_3 g_1^6 g_2^2
- \frac{385}{1296} \zeta_3 N g_1^8
- \frac{1919}{17496} N g_1^6 g_2^2
- \frac{1937}{3359232} N^2 g_1^6 g_2^2
- \frac{3409}{839808} N^2 g_1^8
- \frac{64289}{6718464} N g_1^4 g_2^4
\right. \nonumber \\
&& \left. ~~~~
- \frac{65701}{1679616} g_1^2 g_2^6
- \frac{829471}{839808} g_1^8
\right] ~+~ O(g_i^{10})
\end{eqnarray}
to four loops.

\end{widetext}

\bibliography{references}

@article{Caron-Huot:2022eqs,
    author = "Caron-Huot, Simon and Kolo{\u{g}}lu, Murat and Kravchuk, Petr and Meltzer, David and Simmons-Duffin, David",
    title = "{Detectors in weakly-coupled field theories}",
    eprint = "2209.00008",
    archivePrefix = "arXiv",
    primaryClass = "hep-th",
    reportNumber = "CALT-TH 2022-31",
    doi = "10.1007/JHEP04(2023)014",
    journal = "JHEP",
    volume = "2023",
    pages = "014",
    year = "2023",
    number = "04"
}

@article{Chai:2021uhv,
    author = "Chai, Noam and Goykhman, Mikhail and Sinha, Ritam",
    title = "{Conformal correlators in the critical $O(N)$ vector model}",
    eprint = "2103.10168",
    archivePrefix = "arXiv",
    primaryClass = "hep-th",
    doi = "10.1103/PhysRevD.105.086026",
    journal = "Phys. Rev. D",
    volume = "105",
    number = "8",
    pages = "086026",
    year = "2022"
}

@article{Chetyrkin:1981qh,
    author = "Chetyrkin, K. G. and Tkachov, F. V.",
    title = "{Integration by parts: The algorithm to calculate $\beta$-functions in 4 loops}",
    doi = "10.1016/0550-3213(81)90199-1",
    journal = "Nucl. Phys. B",
    volume = "192",
    pages = "159--204",
    year = "1981"
}

@article{Ciuchini:1999wy,
    author = "Ciuchini, Massimiliano and Derkachov, Sergey {\'{E}}. and Gracey, J. A. and Manashov, A. N.",
    title = "{Computation of quark mass anomalous dimension at $O(1/N_f^2)$ in quantum chromodynamics}",
    eprint = "hep-ph/9912221",
    archivePrefix = "arXiv",
    reportNumber = "LTH-469, NTZ-27-1999, TPR-99-21",
    doi = "10.1016/S0550-3213(00)00209-1",
    journal = "Nucl. Phys. B",
    volume = "579",
    pages = "56--100",
    year = "2000"
}

@misc{Delmastro:2026dpw,
    author = "Delmastro, Diego and Li, Yan-Yan and Rathore, Dikshant",
    title = "{Does QFT make sense in non-integer dimensions?}",
    eprint = "2607.05338",
    archivePrefix = "arXiv",
    primaryClass = "hep-th",
    month = "7",
    year = "2026"
}

@misc{Derkachov:1993uw,
    author = "Derkachov, Sergey {\'{E}}. and Kivel, N. A. and Stepanenko, A. S. and Vasiliev, A. N.",
    title = "{On calculation in $1/n$ expansions of critical exponents in the Gross-Neveu model with the conformal technique}",
    eprint = "hep-th/9302034",
    archivePrefix = "arXiv",
    reportNumber = "SACLAY-SPH-T-93-016",
    month = "2",
    year = "1993"
}

@article{Derkachov:1997ch,
    author = "Derkachov, Sergey {\'{E}}. and Manashov, A. N.",
    title = "{A simple scheme for the calculation of the anomalous dimensions of composite operators in the $1/N$ expansion}",
    eprint = "hep-th/9710015",
    archivePrefix = "arXiv",
    reportNumber = "SPBU-IP-97-17, NORDITA-97-69",
    doi = "10.1016/S0550-3213(98)00103-5",
    journal = "Nucl. Phys. B",
    volume = "522",
    pages = "301--320",
    year = "1998"
}

@article{Derkachov:1998js,
      author         = "Derkachov, Sergey {\'{E}}. and Manashov, A. N.",
      title          = "{Critical dimensions of composite operators in the nonlinear $\sigma$-model}",
      journal        = "Theor. Math. Phys.",
      volume         = "116",
      year           = "1998",
      pages          = "1034-1049",
      doi            = "10.1007/BF02557145",
      note           = "[Teor. Mat. Fiz. 116, 379 (1998)]",
      SLACcitation   = "%%CITATION = TMPHA,116,1034;%%"
}

@article{El-Showk:2012cjh,
    author = "El-Showk, Sheer and Paulos, Miguel F. and Poland, David and Rychkov, Slava and Simmons-Duffin, David and Vichi, Alessandro",
    title = "{Solving the 3D Ising model with the conformal bootstrap}",
    eprint = "1203.6064",
    archivePrefix = "arXiv",
    primaryClass = "hep-th",
    reportNumber = "LPTENS-12-07",
    doi = "10.1103/PhysRevD.86.025022",
    journal = "Phys. Rev. D",
    volume = "86",
    pages = "025022",
    year = "2012"
}

@article{Fei:2014yja,
    author = "Fei, Lin and Giombi, Simone and Klebanov, Igor R.",
    title = "{Critical $O(N)$ models in $6-\epsilon$ dimensions}",
    eprint = "1404.1094",
    archivePrefix = "arXiv",
    primaryClass = "hep-th",
    reportNumber = "PUPT-2463",
    doi = "10.1103/PhysRevD.90.025018",
    journal = "Phys. Rev. D",
    volume = "90",
    number = "2",
    pages = "025018",
    year = "2014"
}

@article{Fei:2014xta,
    author = "Fei, Lin and Giombi, Simone and Klebanov, Igor R. and Tarnopolsky, Grigory",
    title = "{Three loop analysis of the critical $O(N)$ models in $6-\epsilon$ dimensions}",
    eprint = "1411.1099",
    archivePrefix = "arXiv",
    primaryClass = "hep-th",
    reportNumber = "PUPT-2474",
    doi = "10.1103/PhysRevD.91.045011",
    journal = "Phys. Rev. D",
    volume = "91",
    number = "4",
    pages = "045011",
    year = "2015"
}

@article{Goykhman:2019kcj,
    author = "Goykhman, Mikhail and Smolkin, Michael",
    title = "{Vector model in various dimensions}",
    eprint = "1911.08298",
    archivePrefix = "arXiv",
    primaryClass = "hep-th",
    doi = "10.1103/PhysRevD.102.025003",
    journal = "Phys. Rev. D",
    volume = "102",
    number = "2",
    pages = "025003",
    year = "2020"
}

@article{Gracey:1991yz,
    author = "Gracey, J. A.",
    title = "{Critical exponent $\eta$ at $O(1/N^3)$ for the supersymmetric $O(N)$ $\sigma$ model}",
    reportNumber = "HU-TFT-91-15",
    doi = "10.1016/0370-2693(91)90641-3",
    journal = "Phys. Lett. B",
    volume = "262",
    pages = "49--53",
    year = "1991"
}

@article{Gracey:1993kc,
    author = "Gracey, J. A.",
    title = "{Computation of critical exponent $\eta$ at $O(1/N^3)$ in the four-Fermi model in arbitrary dimensions}",
    eprint = "hep-th/9306107",
    archivePrefix = "arXiv",
    reportNumber = "LTH-313",
    doi = "10.1142/S0217751X94000340",
    journal = "Int. J. Mod. Phys. A",
    volume = "9",
    pages = "727--744",
    year = "1994"
}

@article{Gracey:1993sn,
    author = "Gracey, J. A.",
    title = "{Electron mass anomalous dimension at $O(1/N_f^2)$ in quantum electrodynamics}",
    eprint = "hep-th/9309092",
    archivePrefix = "arXiv",
    reportNumber = "LTH-316",
    doi = "10.1016/0370-2693(93)91017-H",
    journal = "Phys. Lett. B",
    volume = "317",
    pages = "415--420",
    year = "1993"
}

@article{Gracey:2021yyl,
    author = "Gracey, J. A.",
    title = "{Critical exponent $\eta$ at $O(1/N^3)$ in the chiral XY model using the large $N$ conformal bootstrap}",
    eprint = "2101.03385",
    archivePrefix = "arXiv",
    primaryClass = "hep-th",
    reportNumber = "LTH 1251",
    doi = "10.1103/PhysRevD.103.065018",
    journal = "Phys. Rev. D",
    volume = "103",
    number = "6",
    pages = "065018",
    year = "2021"
}

@article{Gracey:2018qba,
    author = "Gracey, J. A.",
    title = "{Large $N$ critical exponents for the chiral Heisenberg Gross-Neveu universality class}",
    eprint = "1801.01320",
    archivePrefix = "arXiv",
    primaryClass = "hep-th",
    reportNumber = "LTH-1147",
    doi = "10.1103/PhysRevD.97.105009",
    journal = "Phys. Rev. D",
    volume = "97",
    number = "10",
    pages = "105009",
    year = "2018"
}

@article{Gracey:2020tkk,
    author = "Gracey, John A. and Ryttov, Thomas A. and Shrock, Robert",
    title = "{Renormalization-group behavior of $\phi^3$ theories in $d=6$ dimensions}",
    eprint = "2007.12234",
    archivePrefix = "arXiv",
    primaryClass = "hep-th",
    reportNumber = "LTH-1240, CP3-SDU-2020-n, YITP-SB-2020-20",
    doi = "10.1103/PhysRevD.102.045016",
    journal = "Phys. Rev. D",
    volume = "102",
    number = "4",
    pages = "045016",
    year = "2020"
}

@article{Henriksson:2022gpa,
    author = "Henriksson, Johan and Kousvos, Stefanos R. and Reehorst, Marten",
    title = "{Spectrum continuity and level repulsion: the Ising CFT from infinitesimal to finite $\epsilon$}",
    eprint = "2207.10118",
    archivePrefix = "arXiv",
    primaryClass = "hep-th",
    doi = "10.1007/JHEP02(2023)218",
    journal = "JHEP",
    volume = "2023",
    pages = "218",
    year = "2023",
    number = "02"
}

@article{Henriksson:2022rnm,
    author = "Henriksson, Johan",
    title = "{The critical $O(N)$ CFT: Methods and conformal data}",
    eprint = "2201.09520",
    archivePrefix = "arXiv",
    primaryClass = "hep-th",
    doi = "10.1016/j.physrep.2022.12.002",
    journal = "Phys. Rept.",
    volume = "1002",
    pages = "1--72",
    year = "2023"
}

@article{Kadanoff:1966wm,
    author = "Kadanoff, L. P.",
    title = "{Scaling laws for Ising models near $T_c$}",
    doi = "10.1103/PhysicsPhysiqueFizika.2.263",
    journal = "Physics Physique Fizika",
    volume = "2",
    pages = "263--272",
    year = "1966"
}

@article{Kompaniets:2017yct,
    author = "Kompaniets, Mikhail V. and Panzer, Erik",
    title = "{Minimally subtracted six-loop renormalization of $O(n)$-symmetric $\phi^4$ theory and critical exponents}",
    eprint = "1705.06483",
    archivePrefix = "arXiv",
    primaryClass = "hep-th",
    doi = "10.1103/PhysRevD.96.036016",
    journal = "Phys. Rev. D",
    volume = "96",
    number = "3",
    pages = "036016",
    year = "2017"
}

@article{Korchemsky:2015cyx,
    author = "Korchemsky, G. P.",
    title = "{On level crossing in conformal field theories}",
    eprint = "1512.05362",
    archivePrefix = "arXiv",
    primaryClass = "hep-th",
    reportNumber = "IPHT-T15-213",
    doi = "10.1007/JHEP03(2016)212",
    journal = "JHEP",
    volume = "2016",
    pages = "212",
    year = "2016",
    number = "03"
}

@article{Kotikov:2018wxe,
    author = "Kotikov, A. V. and Teber, S.",
    title = "{Multi-loop techniques for massless Feynman diagram calculations}",
    eprint = "1805.05109",
    archivePrefix = "arXiv",
    primaryClass = "hep-th",
    doi = "10.1134/S1063779619010039",
    journal = "Phys. Part. Nucl.",
    volume = "50",
    number = "1",
    pages = "1--41",
    year = "2019"
}

@article{Lang:1993ct,
    author = "Lang, K. and R{\"{u}}hl, W.",
    title = "{Critical non-linear $O(N)$ $\sigma$-models at $2<d<4$: The degeneracy of quasi-primary fields and its resolution}",
    reportNumber = "KL-TH-93-7",
    doi = "10.1007/BF01413189",
    journal = "Z. Phys. C",
    volume = "61",
    pages = "495--510",
    year = "1994"
}

@article{Li:2025knf,
    author = "Li, Yue-Zhou and Simmons-Duffin, David",
    title = "{Regge trajectories, detectors, and distributions in the critical $O(N)$ model}",
    eprint = "2506.06419",
    archivePrefix = "arXiv",
    primaryClass = "hep-th",
    doi = "10.1007/JHEP02(2026)149",
    journal = "JHEP",
    volume = "2026",
    pages = "149",
    year = "2026",
    number = "02"
}

@article{Manashov:2016uam,
    author = "Manashov, A. N. and Skvortsov, E. D.",
    title = "{Higher-spin currents in the Gross-Neveu model at $1/n^2$}",
    eprint = "1610.06938",
    archivePrefix = "arXiv",
    primaryClass = "hep-th",
    reportNumber = "DESY-16-197, LMU-ASC-51-16",
    doi = "10.1007/JHEP01(2017)132",
    journal = "JHEP",
    volume = "2017",
    pages = "132",
    year = "2017",
    number = "01"
}

@article{Manashov:2026tcd,
    author = "Manashov, Alexander N. and Shumilov, Leonid A.",
    title = "{Correction exponents in the chiral Heisenberg model at $1/N^2$: singular contributions and operator mixing}",
    eprint = "2603.21989",
    archivePrefix = "arXiv",
    primaryClass = "hep-th",
    reportNumber = "PUBDB-2026-00987",
    doi = "10.1140/epjc/s10052-026-15866-y",
    journal = "Eur. Phys. J. C",
    volume = "86",
    number = "6",
    pages = "648",
    year = "2026"
}

@article{Manashov:2025kgf,
    author = "Manashov, A. N. and Moch, S. and Shumilov, L. A.",
    title = "{Anomalous dimensions at small spins}",
    eprint = "2506.05132",
    archivePrefix = "arXiv",
    primaryClass = "hep-th",
    reportNumber = "DESY-25-077",
    doi = "10.1007/JHEP09(2025)106",
    journal = "JHEP",
    volume = "2025",
    pages = "106",
    year = "2025",
    number = "09"
}

@article{Petkou:1994ad,
    author = "Petkou, Anastasios",
    title = "{Conserved currents, consistency relations, and operator product expansions in the conformally invariant $O(N)$ vector model}",
    eprint = "hep-th/9410093",
    archivePrefix = "arXiv",
    reportNumber = "DAMTP-94-12",
    doi = "10.1006/aphy.1996.0068",
    journal = "Annals Phys.",
    volume = "249",
    pages = "180--221",
    year = "1996"
}

@article{Poland:2018epd,
    author = "Poland, David and Rychkov, Slava and Vichi, Alessandro",
    title = "{The conformal bootstrap: Theory, numerical techniques, and applications}",
    eprint = "1805.04405",
    archivePrefix = "arXiv",
    primaryClass = "hep-th",
    doi = "10.1103/RevModPhys.91.015002",
    journal = "Rev. Mod. Phys.",
    volume = "91",
    pages = "015002",
    year = "2019"
}

@article{Speer:1968qxh,
    author = "Speer, Eugene R.",
    title = "{Analytic renormalization}",
    doi = "10.1063/1.1664729",
    journal = "J. Math. Phys.",
    volume = "9",
    number = "9",
    pages = "1404",
    year = "1968"
}

@book{Speer:1969sjv,
    author = "Speer, Eugene R.",
    title = "{Generalized Feynman Amplitudes}",
    isbn = "978-0-691-08066-6",
    publisher = "Princeton University Press",
    month = "4",
    year = "1969",
    series = "Annals of Mathematics Studies",
    volume = "62",
    doi = "10.1515/9781400881864"
}

@article{Vasiliev:1982dc,
    author = "Vasiliev, A. N. and Pismak, Yu. M. and Honkonen, Yu. R.",
    title = "{$1/n$ expansion: calculation of the exponent $\eta$ in the order $1/n^3$ by the conformal bootstrap method}",
    doi = "10.1007/BF01015292",
    journal = "Theor. Math. Phys.",
    volume = "50",
    pages = "127--134",
    year = "1982"
}

@article{Vasiliev:1993ux,
      author         = "Vasiliev, A. N. and Stepanenko, A. S.",
      title          = "{A method of calculating the critical dimensions of composite operators in the massless nonlinear $\sigma$ model}",
      journal        = "Theor. Math. Phys.",
      volume         = "94",
      year           = "1993",
      pages          = "471-481",
      doi            = "10.1007/BF01015903",
      note           = "[Teor. Mat. Fiz. 95, 160 (1993)]",
      SLACcitation   = "%%CITATION = TMPHA,94,471;%%"
}

@article{Vasiliev:1975mq,
      author         = "Vasiliev, A. N. and Nalimov, M. {\relax Yu}.",
      title          = "{Analog of dimensional regularization for calculation of the renormalization-group functions in the $1/n$ expansion for arbitrary dimension of space}",
      journal        = "Theor. Math. Phys.",
      volume         = "55",
      year           = "1983",
      pages          = "423-431",
      doi            = "10.1007/BF01015800",
      note           = "[Teor. Mat. Fiz. 55, 163 (1983)]",
      SLACcitation   = "%%CITATION = TMPHA,55,423;%%"
}

@article{Vasiliev:1992wr,
    author = "Vasiliev, A. N. and Derkachov, Sergey {\'{E}}. and Kivel, N. A. and Stepanenko, A. S.",
    title = "{The $1/n$ expansion in the Gross-Neveu model: Conformal bootstrap calculation of the index $\eta$ in order $1/n^3$}",
    doi = "10.1007/BF01019324",
    journal = "Theor. Math. Phys.",
    volume = "94",
    pages = "127--136",
    year = "1993"
}

@book{Vasilev:2004yr,
      author         = "Vasil'ev, A. N.",
      title          = "{The Field Theoretic Renormalization Group in Critical Behavior Theory and Stochastic Dynamics}",
      year           = "2004",
      SLACcitation   = "%%CITATION = INSPIRE-670459;%%",
    publisher = "Chapman and Hall/CRC",
    address = "Boca Raton",
    doi = "10.1201/9780203483565"
}

@article{Wilson:1973jj,
    author = "Wilson, K. G. and Kogut, John B.",
    title = "{The renormalization group and the $\epsilon$ expansion}",
    doi = "10.1016/0370-1573(74)90023-4",
    journal = "Phys. Rept.",
    volume = "12",
    pages = "75--199",
    year = "1974"
}

@article{Zerf:2017zqi,
    author = "Zerf, Nikolai and Mihaila, Luminita N. and Marquard, Peter and Herbut, Igor F. and Scherer, Michael M.",
    title = "{Four-loop critical exponents for the Gross-Neveu-Yukawa models}",
    eprint = "1709.05057",
    archivePrefix = "arXiv",
    primaryClass = "hep-th",
    reportNumber = "DESY-17-133",
    doi = "10.1103/PhysRevD.96.096010",
    journal = "Phys. Rev. D",
    volume = "96",
    number = "9",
    pages = "096010",
    year = "2017"
}

@book{Zinn-Justin:1989rgp,
    author = "Zinn-Justin, Jean",
    title = "{Quantum Field Theory and Critical Phenomena}",
    isbn = "978-0-19-899489-3, 978-0-19-850923-3, 978-0-19-883462-5",
    publisher = "Oxford University Press",
    series = "International Series of Monographs on Physics",
    volume = "171",
    month = "12",
    year = "2025",
    edition = "5th"
}

@article{Broadhurst:1996yc,
    author = "Broadhurst, David J. and Kotikov, A. V.",
    title = "{Compact analytical form for non-zeta terms in critical exponents at order $1/N^3$}",
    eprint = "hep-th/9612013",
    archivePrefix = "arXiv",
    reportNumber = "OUT-4102-67",
    doi = "10.1016/S0370-2693(98)01146-0",
    journal = "Phys. Lett. B",
    volume = "441",
    pages = "345--353",
    year = "1998"
}

@article{Gracey:2024mrw,
    author = "Gracey, J. A.",
    title = "{Four loop renormalization in six dimensions using Forcer}",
    eprint = "2405.00413",
    archivePrefix = "arXiv",
    primaryClass = "hep-th",
    reportNumber = "LTH 1369",
    doi = "10.1103/PhysRevD.110.045015",
    journal = "Phys. Rev. D",
    volume = "110",
    number = "4",
    pages = "045015",
    year = "2024"
}

@article{Gracey:2015tta,
    author = "Gracey, J. A.",
    title = "{Four loop renormalization of $\phi^3$ theory in six dimensions}",
    eprint = "1506.03357",
    archivePrefix = "arXiv",
    primaryClass = "hep-th",
    reportNumber = "LTH-1046",
    doi = "10.1103/PhysRevD.92.025012",
    journal = "Phys. Rev. D",
    volume = "92",
    number = "2",
    pages = "025012",
    year = "2015"
}

@misc{Vermaseren:2000nd,
    author = "Vermaseren, J. A. M.",
    title = "{New features of FORM}",
    eprint = "math-ph/0010025",
    archivePrefix = "arXiv",
    month = "10",
    year = "2000"
}

@article{Vladimirov:1979zm,
    author = "Vladimirov, A. A.",
    title = "{Method for Computing Renormalization Group Functions in Dimensional Renormalization Scheme}",
    reportNumber = "JINR-E2-12248",
    doi = "10.1007/BF01018394",
    journal = "Theor. Math. Phys.",
    volume = "43",
    pages = "417",
    year = "1980"
}

@misc{Davies:2026cci,
    author = "Davies, J. and Kaneko, T. and Marinissen, C. and Ueda, T. and Vermaseren, J. A. M.",
    title = "{FORM Version 5.0}",
    eprint = "2601.19982",
    archivePrefix = "arXiv",
    primaryClass = "hep-ph",
    month = "1",
    year = "2026"
}

@article{Ruijl:2017cxj,
    author = "Ruijl, B. and Ueda, T. and Vermaseren, J. A. M.",
    title = "{Forcer, a FORM program for the parametric reduction of four-loop massless propagator diagrams}",
    eprint = "1704.06650",
    archivePrefix = "arXiv",
    primaryClass = "hep-ph",
    reportNumber = "NIKHEF-2017-019",
    doi = "10.1016/j.cpc.2020.107198",
    journal = "Comput. Phys. Commun.",
    volume = "253",
    pages = "107198",
    year = "2020"
}

@article{Ueda:2016yjm,
    author = "Ueda, T. and Ruijl, B. and Vermaseren, J. A. M.",
    title = "{Forcer: a FORM program for 4-loop massless propagators}",
    eprint = "1607.07318",
    archivePrefix = "arXiv",
    primaryClass = "hep-ph",
    reportNumber = "NIKHEF-2016-036",
    doi = "10.22323/1.260.0070",
    journal = "Proc. Sci.",
    volume = "LL2016",
    pages = "070",
    year = "2016"
}

@article{Gracey:2021yvb,
    author = "Gracey, J. A.",
    title = "{Five loop renormalization of the Wess-Zumino model}",
    eprint = "2108.13133",
    archivePrefix = "arXiv",
    primaryClass = "hep-th",
    reportNumber = "LTH 1266",
    doi = "10.1103/PhysRevD.105.025004",
    journal = "Phys. Rev. D",
    volume = "105",
    number = "2",
    pages = "025004",
    year = "2022"
}

@article{Gracey:2026obn,
    author = "Gracey, J. A.",
    title = "{Large $N$ conformal bootstrap and chirality}",
    eprint = "2607.11332",
    archivePrefix = "arXiv",
    primaryClass = "hep-th",
    doi = "10.22323/1.521.0061",
    journal = "Proc. Sci.",
    volume = "LL2026",
    pages = "061",
    year = "2026"
}

@article{Nogueira:1991ex,
    author = "Nogueira, Paulo",
    title = "{Automatic Feynman graph generation}",
    reportNumber = "IFM-7-91",
    doi = "10.1006/jcph.1993.1074",
    journal = "J. Comput. Phys.",
    volume = "105",
    pages = "279--289",
    year = "1993"
}

@misc{Jack:2026npe,
    author = "Jack, Ian and Osborn, Hugh",
    title = "{$\phi^6$ at $6$ (and some $8$) loops in $3d$}",
    eprint = "2605.19810",
    archivePrefix = "arXiv",
    primaryClass = "hep-th",
    month = "5",
    year = "2026"
}

@article{Adzhemyan:2026whu,
    author = "Adzhemyan, L. Ts. and Kompaniets, M. V. and Trenogin, A. V.",
    title = "{Six-loop renormalization group analysis of the~{\ensuremath{\varphi}}4+{\ensuremath{\varphi}}6{\ensuremath{\varphi}}4+{\ensuremath{\varphi}}6 model}",
    eprint = "2601.21515",
    archivePrefix = "arXiv",
    primaryClass = "cond-mat.stat-mech",
    doi = "10.4213/tmf11175",
    journal = "Teor. Mat. Fiz.",
    volume = "227",
    number = "3",
    pages = "431--445",
    year = "2026"
}

@article{Borinsky:2021jdb,
    author = "Borinsky, M. and Gracey, J. A. and Kompaniets, M. V. and Schnetz, O.",
    title = "{Five-loop renormalization of {\ensuremath{\phi}}3 theory with applications to the Lee-Yang edge singularity and percolation theory}",
    eprint = "2103.16224",
    archivePrefix = "arXiv",
    primaryClass = "hep-th",
    reportNumber = "Nikhef-2021-006, LTH-1254",
    doi = "10.1103/PhysRevD.103.116024",
    journal = "Phys. Rev. D",
    volume = "103",
    number = "11",
    pages = "116024",
    year = "2021"
}

\end{document}